\documentclass{arxivpreprint}
\usepackage{amsmath,amssymb,bm}
\usepackage{booktabs}
\usepackage{siunitx}
\usepackage{float}
\usepackage{ragged2e}
\usepackage[section]{placeins}
\usepackage{etoolbox}

\newcommand{\dx}{\Delta x}
\newcommand{\dt}{\Delta t}
\newcommand{\Dop}{\mathcal{D}}
\newcommand{\tDop}{\widetilde{\mathcal{D}}}
\newcommand{\ppw}{\mathrm{ppw}}

\hypersetup{pdftitle={Full-wave simulation of nonlinear heterogeneous attenuating media designed at the discrete symbol for low-points-per-wavelength propagation},pdfauthor={Gianmarco F Pinton}}
\begin{document}
\justifying
\fancyhead[R]{G F Pinton}

\articletype{Paper}

\title{Full-wave simulation of nonlinear heterogeneous attenuating media designed at the discrete symbol for low-points-per-wavelength propagation}

\author{Gianmarco F Pinton$^{1,*}$}

\affil{$^1$Joint Department of Biomedical Engineering, University of North
Carolina at Chapel Hill and North Carolina State University, Chapel Hill,
NC, USA}

\affil{$^*$Author to whom any correspondence should be addressed.}

\email{gia@email.unc.edu}


\begin{abstract}
Full-wave simulations of ultrasound underlie image formation,
transcranial focusing, treatment planning, full-waveform inversion and
the generation of training data for machine learning. The domains are
hundreds to thousands of wavelengths across, and the computational cost
is determined by two quantities, the points per wavelength (ppw) at
which the field is sampled and the memory stored in each cell. In three
dimensions the cost grows as the fourth power of the ppw. Here we reduce
both quantities in a finite-difference time-domain (FDTD) solver by
calibrating the stencil, the attenuation and the absorbing boundary
against the discrete dispersion relation of the scheme at the operating
sampling. Stencil coefficients re-optimized for coarse sampling lower
the required sampling from $8$ to $5.75$~ppw at unchanged stencil width
and with the same accumulated phase error over $50$ wavelengths, which is
$3.75$ times fewer operations in three dimensions.
Power-law attenuation is reformulated as a spatial operator with four
coefficients per material and no stored state. It replaces the
relaxation mechanisms, which need six full-grid fields per mechanism in
three dimensions, at a computational cost of $0.9\%$ per time step in
two dimensions and $3.4\%$ in three, and it reproduces power laws with
exponents from $0.5$ to $2$ to within $2.7\%$ over one octave. The
absorbing layer is rebuilt without stored state as an amplitude taper
and a real coordinate stretch. Its profiles are optimized by gradient
descent through a differentiable twin, a differentiable implementation
that reproduces each term of the solver to within $10^{-6}$ of the
receiver signals and whose gradients are verified
against independently derived adjoints. The optimized layer improves on a
sponge of the same footprint by $36.9$~dB in two dimensions and by
$30.7$~dB in three. In a three-dimensional benchmark the recalibrated
stencil, the attenuation operator and the optimized layer together run
$2.33$ times faster than the $8$-ppw solver, and $3.90$ times faster with
a second diagonal stencil class. The receiver signals reproduce a $16$-ppw reference to
within $2.4^{\circ}$ of phase and $1.4\%$ of peak amplitude, compared with
$1.3^{\circ}$ and $0.5\%$ for the $8$-ppw solver. A
transcranial simulation of $508$ million cells runs on one graphics
processor in $37.6$~GB and $8.8$ minutes, a volume that would not fit on
that processor with the relaxation mechanisms. The differentiable twin also
provides the gradients of the receiver signals with respect to sound
speed, density, nonlinearity, attenuation and the source waveform, which
full-waveform inversion and physics-informed learning require. A
gradient through the differentiable twin takes $2.3$ times as long as
its forward pass, and a GPU adjoint, which includes the new
attenuation operator and absorbing layer, computes a three-dimensional
gradient in $4.4$ to $4.9$ times the duration of a forward simulation. Large
three-dimensional full-wave simulations, and gradient-based inversion
through the same discrete physics, are therefore practical on a single
graphics processor.
\end{abstract}

\section{Introduction}
\label{sec:intro}
Full-wave simulation of ultrasound in the body requires nonlinear,
heterogeneous, attenuating acoustics over domains hundreds to thousands
of wavelengths across. Simulations of this kind underlie image formation from
recorded channel data~\cite{pinton2009}, transcranial focusing and
aberration correction~\cite{aubry2003,marquet2009}, treatment planning
for therapy and for neuromodulation~\cite{aubrybench2022,neuronarxiv},
prediction of heat deposition and thermal dose~\cite{pinton2011},
propagation through heterogeneous and layered materials of many
kinds~\cite{mast1997}, recovery of medium properties by full-waveform
inversion~\cite{guasch2020,stride}, and the generation of training data
for machine learning~\cite{luna,phantom}. Their computational demand is
set almost entirely by how coarsely the wave may be sampled. In three
dimensions plus time the
computation scales as the fourth power of the points per wavelength
($\ppw$), so a solver that reaches at $5.75~\ppw$ the accuracy of an
$8$-$\ppw$ solver computes the same physics with $3.75\times$ fewer
operations and holds a volume $2.7$ times larger in the same memory.
These simulations run on graphics processors whose
throughput is limited by memory bandwidth, so the memory each cell
occupies sets the largest volume one device can hold as well as the
data each time step has to move. Points per wavelength and bytes per
cell are therefore the two principal metrics in this paper.

Learning-based methods add a demand for throughput. Recorded data have
no label against which a reconstruction can be evaluated, and a
simulation provides that label. Networks for image reconstruction,
beamforming, compounding, segmentation and sound-speed
estimation~\cite{luna,phantom,hyun2019,luchies2018,gasse2017,nair2020,feigin2019}
are trained on thousands of independent simulations, so the size of a
dataset is limited by the throughput of one device.

Several established approaches address this class of problem, and they
can be grouped by the physical approximations they make.
Impulse-response simulators of the Field II
type~\cite{jensen1992,jensen1996} compute transmit--receive fields of
arbitrary apertures under linear propagation in a homogeneous medium,
and they do not model heterogeneity, multiple scattering or nonlinearity.
One-way methods such as the heterogeneous angular spectrum approach
propagate a field forward through phase screens at very low cost, and
they omit the reverberation and backscatter that a full-wave method
retains~\cite{asmhet}. Pseudospectral and $k$-space solvers reach high accuracy per grid point
by evaluating spatial derivatives globally, which in three dimensions
requires a fast Fourier transform of the entire field at each time
step~\cite{treeby2010,treeby2012,kwavepython}. That transform is a global operation. Each
derivative uses all $N$ cells and the $O(N\log N)$ computation moves data
across the whole domain. A finite-difference stencil uses only its local
neighbourhood. Each cell is updated from a fixed number of neighbours and
independently of the other cells within a time step, so a graphics
processor advances all cells concurrently, and this advantage is largest
in three dimensions. The speed of a stencil is
then determined by the state variables stored in each cell and by the
memory accessed for each cell, and both can be reduced by design.

Finite-difference time-domain solvers of the Fullwave family keep the
physics on a local stencil and resolve weak nonlinearity, power-law
attenuation, and heterogeneity in density, sound speed, nonlinearity and
attenuation cell by cell~\cite{pinton2009,fullwave2,fullwave25}.
Attenuation is the most difficult of those properties to model. The
power laws measured in soft tissue are empirical and differ between
materials in magnitude and in exponent. Attenuation is also the only
term that needs auxiliary state beyond the field variables, and the
absorbing layer is built from the same mechanism, so a change to it
reaches the boundary as well as the interior.

Spatial accuracy at
coarse sampling comes from dispersion-relation-preserving staggered
stencils whose coefficients are optimized against the numerical
dispersion relation itself~\cite{tamwebb1993,holberg1987,tanhuang2014},
and the published dispersion-optimized tables were optimized at
$8~\ppw$. The same optimization can be solved again for a coarser band
at unchanged support.
The construction is not new~\cite{tanhuang2014}.
What is new is the band it is solved for and the analysis that weighs
accuracy against computational cost. This analysis compares a wider
stencil and a second diagonal class as ways to lower the required
$\ppw$.

Fullwave~2 and 2.5 implement power laws through relaxation mechanisms
embedded in complex coordinate-stretched derivatives~\cite{fullwave2}.
This formulation is physically accurate, but each mechanism adds six
full-grid fields in three dimensions, and
each is advanced and moved through memory once per step. Here we replace
the relaxation mechanisms with a state-free operator calibrated directly
at the discrete symbol of the new optimized scheme, so the attenuation
law it produces is the target law on the operating grid. Attenuation is then
described by four coefficients attached to the material. The
earlier absorbing boundary was a C-PML built on the
same relaxation machinery~\cite{fullwave2}, and it also
needed auxiliary state. Here the absorbing layer is rebuilt
from the interior's own state-free terms, an amplitude taper and a
real coordinate stretch, and its profiles are optimized at the
operating $\ppw$. Optimizing the coefficients of an absorbing
layer against a measured truncation loss is
established~\cite{abcopt,dampopt}.

Optimizing the absorbing layer requires a differentiable solver, and the
uses of such a solver extend further.
Differentiating a recorded field with respect to sound
speed, density, attenuation, or the source waveform is the operation
that full-waveform inversion, calibration against measurement, and
physics-informed learning are built on. Differentiable wave solvers
and comparisons between a differentiable implementation and the
solver it reproduces are
established~\cite{deepwave,jwave,stride,enzyme}. We build a
differentiable twin that reproduces each term of the scheme in 2D and
3D, and check its gradients against independently derived adjoints. The
profiles optimized in
the twin are used in the solver itself. We call the solver the Fullwave solver where it has to be
distinguished from the twin. The changes that reduce the cost of the forward simulation
also reduce the cost of the gradient, because the gradient is computed on the
same coarse grid and the reverse pass stores
only the pressure and the particle velocity.

Here we reduce both metrics by calibrating each
numerical component against the dispersion relation that the discretized
scheme obeys at the operating sampling. We treat the stencil first,
because the later calibrations depend on it (\S\ref{sec:stencils}). The
attenuation operator is fitted to the numerical solution of that stencil
(\S\ref{sec:splat}), the absorbing layer rescales it inside the boundary
(\S\ref{sec:boundaries}), and a differentiable twin differentiates the
scheme built on it (\S\ref{sec:twin}). Together these changes determine
which problems fit on one device and how fast they run. The combined
improvements are characterized in three dimensions and demonstrated on
transcranial propagation and imaging (\S\ref{sec:composed}).

\section{The physical model and its discretization}
\label{sec:physics}

This section summarizes the physical model and its discretization as
established previously, and the points where this work modifies them.
Sound propagates through a medium that is heterogeneous in density,
sound speed, nonlinearity and attenuation. Each material property may
vary from cell to cell, and the attenuation varies in its magnitude and
in its power-law exponent~\cite{fullwave2,pinton2009}.   %

\subsection{Continuum model}
\label{sec:continuum}

The equations for heterogeneous, weakly nonlinear, attenuating
acoustics in first-order (pressure--velocity) form, as established
previously~\cite{fullwave2,pinton2009}, are
\begin{align}
\rho(\bm{x})\Bigl(1+\frac{p}{K}\Bigr)\,\partial_t \bm{v}
  &= -\nabla_1 p ,
\label{eq:momentum}\\[2pt]
\partial_t p
  &= -K(\bm{x})\Bigl(1+\frac{(1+2\beta)\,p}{K}\Bigr)\,
     \nabla_2\!\cdot\!\bm{v} ,
\label{eq:state}
\end{align}
where $K=\rho c^2$ and $\beta=1+B/2A$ is the coefficient of
nonlinearity.

The spatial operators $\nabla_1,\nabla_2$ are the complex
coordinate-stretched gradient and divergence
(Ref.~\cite{fullwave2}, Eqs.~(1)--(2), (16)--(17)). A single operator
family gives the plain derivative, bulk attenuation with its causal
dispersion, and the absorbing boundary, as three spatially varying
settings of the same formulation. For
each axis and operator $s\in\{1,2\}$ the operators are
\begin{equation}
\frac{\partial}{\partial \tilde{x}_s}
 \;=\; \frac{1}{\kappa_{xs}}\,\frac{\partial}{\partial x}
 \;+\; \sum_{\nu=1}^{N}\zeta^{\nu}_{xs}(t) * \frac{\partial}{\partial x},
\qquad
\zeta^{\nu}_{xs}(t) = -\,\frac{d^{\nu}_{xs}}{\kappa_{xs}^{2}}\;
\exp\!\left[-\Bigl(\frac{d^{\nu}_{xs}}{\kappa_{xs}}
      +\alpha^{\nu}_{xs}\Bigr)t\right] H(t),
\label{eq:stretchdef}
\end{equation}
where $*$ denotes convolution and $H$ the Heaviside function. The
variable $\kappa_{xs}>0$ scales the derivative and hence the
wave speed along the axis, $d^{\nu}_{xs}$ and $\alpha^{\nu}_{xs}$ are
the scaling-dependent and scaling-independent damping profiles, and
$\nu$ indexes the $N$ relaxation mechanisms. Each symbol is a grid
field, which is how heterogeneity enters.
The medium is described by five sets of maps, $c$, $\rho$, $\beta$,
$(\alpha_0,y)$ and the derived $K$, where the pair $(\alpha_0,y)$
defines a power law
\begin{equation}
\alpha(f) \;=\; \alpha_0\,f^{\,y},
\label{eq:powerlaw}
\end{equation}
with $\alpha_0$ in \si{dB.MHz^{-\mathit{y}}.cm^{-1}}. The relaxation
mechanisms add an imaginary part to the derivative, and a plane wave has
wavenumber %
\begin{equation}
k \;=\; \frac{\omega}{c}\left(
 \frac{1}{\kappa_{x1}\kappa_{x2}}
 -\frac{\gamma_1}{\kappa_{x2}}
 -\frac{\gamma_2}{\kappa_{x1}}
 +\gamma_1\gamma_2\right)^{-\frac12},
\qquad
\gamma_s = \sum_{\nu=1}^{N}\frac{d^{\nu}_{xs}}{\kappa_{xs}^{2}}
 \left(\frac{1}{d^{\nu}_{xs}/\kappa_{xs}+\alpha^{\nu}_{xs}+i\omega}\right),
\label{eq:kcomplex}
\end{equation}
with $c=\sqrt{K/\rho}$. Stretching both operators equally attenuates
without dispersion, which is how a matched layer is implemented, and
letting them differ supplies the causal Kramers--Kr\"onig phase velocity
of a power law.  %
In this formulation attenuation needs $N\ge1$ and therefore auxiliary
state, and removing the memory and computation that state consumes is
the main departure of this work (\S\ref{sec:splat}).

\subsection{Discretization}
\label{sec:discrete}

Space is a uniform Cartesian grid of spacing $\dx$, with $p$ at the
cell centres and each velocity component staggered by half a cell along
its own axis, and time advances by leapfrog with step $\dt$. Two
nondimensional numbers characterize the scheme, the local Courant ratio
$r(\bm{x})=c(\bm{x})\dt/\dx$ and $\ppw=\lambda/\dx=2\pi/(k\dx)$.

\begin{figure}[t!]
\centering
\includegraphics[width=0.85\textwidth]{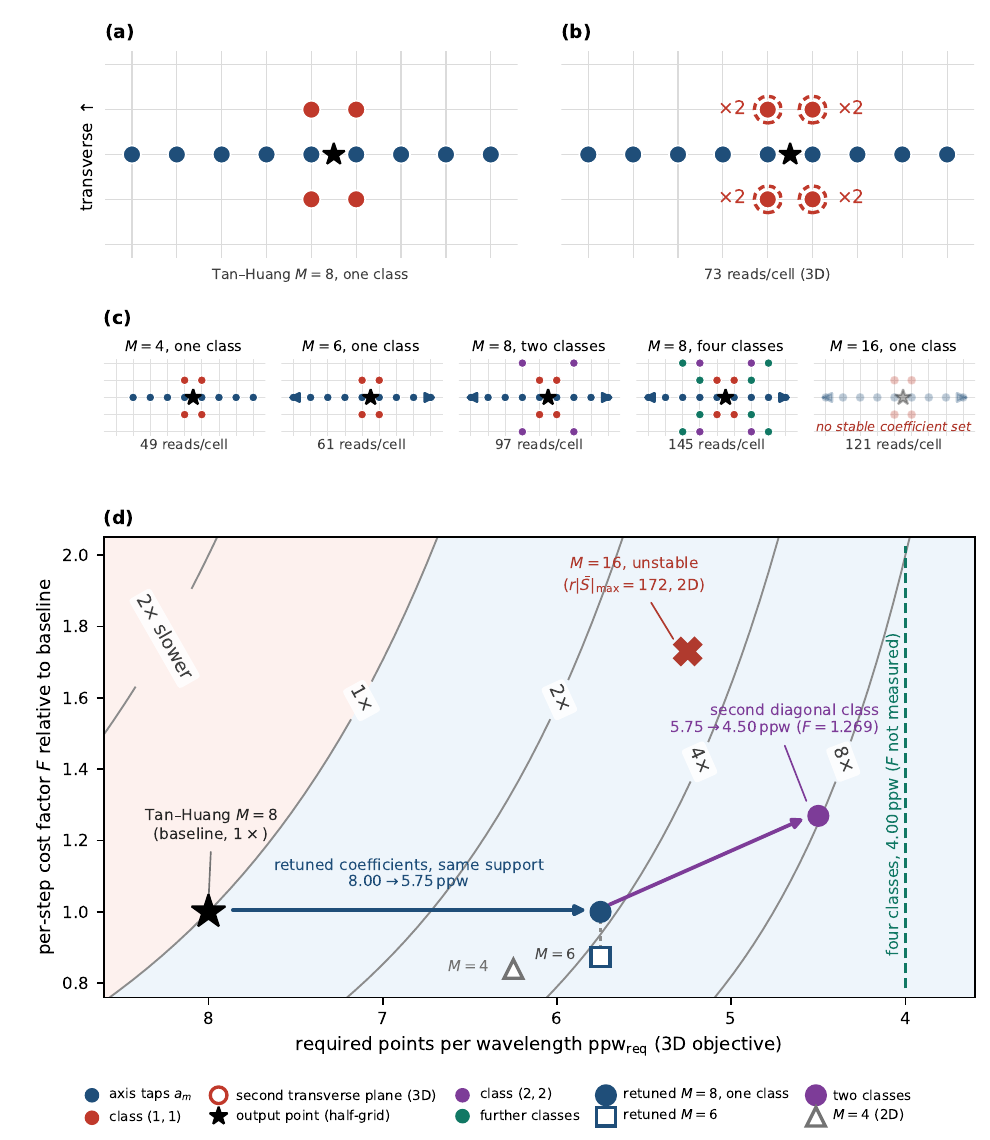}
\caption{\textbf{(a)} The Tan--Huang
$M{=}8$ stencil (Eq.~\ref{eq:Dop}) with the single rhombus class
$(1,1)$, four diagonal taps weighted $d_{22}$, in two dimensions.
\textbf{(b)} In three dimensions the same class is applied in both
transverse planes of each velocity component, giving eight diagonal taps
for one coefficient, the $(d{-}1)$ multiplicity of Eq.~(\ref{eq:slope}).
\textbf{(c)} The alternative supports, each annotated with its pressure
reads per cell in three dimensions. The values for $M{=}8$ and $M{=}6$,
$73$ and $61$, are measured, and the others follow the same counting
rule. \textbf{(d)} Each candidate at its required $\ppw$ and per-step
factor $F$, over contours of the $\ppw^{4}$ law, so the contour through
a point gives its modelled relative cost. The $M{=}4$ and $M{=}16$ points are
two-dimensional values.}
\label{fig:st-payoff}
\label{fig:st-geometry}
\end{figure}

The derivatives are evaluated with the operator $\Dop_x$, a
dispersion-relation-preserving (DRP) staggered
stencil~\cite{tanhuang2014} with $M$ half-grid axis taps $a_m$ and one
\emph{rhombus} correction $d_{22}$ that couples the transverse direction
(Fig.~\ref{fig:st-geometry}). Acting on the pressure, it gives a
quantity co-located with $u$,
\begin{equation}
\bigl(\Dop_x\,p\bigr)_{i+\frac12,j}
= \frac{1}{\dx}\Biggl[
\sum_{m=0}^{M-1} a_m\bigl(p_{i+m+1,\,j}-p_{i-m,\,j}\bigr)
\;+\; d_{22}\bigl(p_{i+1,j+1}-p_{i,j+1}+p_{i+1,j-1}-p_{i,j-1}\bigr)
\Biggr],
\label{eq:Dop}
\end{equation}
and $\Dop_y$ is analogous. The pressure update uses the transpose,
\begin{equation}
\bigl(\Dop_x^{\mathsf{T}} u\bigr)_{i,j}
= \frac{1}{\dx}\Biggl[
\sum_{m=0}^{M-1} a_m\bigl(u_{i+m,\,j}-u_{i-m-1,\,j}\bigr)
\;+\; d_{22}\bigl(u_{i,j+1}-u_{i-1,j+1}+u_{i,j-1}-u_{i-1,j-1}\bigr)
\Biggr].
\label{eq:DopT}
\end{equation}
Because the update uses the exact transpose, the semi-discrete system
is skew-adjoint and the lossless scheme conserves a discrete energy. The
quantity $\bar S(k\dx,\bm{n})$ used throughout is the discrete spatial
symbol of the stencil, the factor by which it scales a plane wave of
grid wavenumber $k\dx$ travelling along the unit direction $\bm{n}$.
The adjoint of
\S\ref{sec:twin} is the transpose of the forward update.
The coefficients $a_m$ and $d_{22}$ are polynomials in
the local Courant ratio, evaluated per Courant zone~\cite{fullwave25code},
so each material is dispersion-optimal at its own $r$. The spatial
coefficients are optimized in the joint time--space domain, so the
spatial truncation error cancels the leading temporal error of the
leapfrog at each $r$~\cite{tanhuang2014}.

The convolution of Eq.~(\ref{eq:stretchdef}) is evaluated with one
auxiliary memory field per mechanism, and each mechanism obeys a
first-order recursion,
\begin{equation}
\tDop_{x,s} \;=\; \frac{1}{\kappa_{xs}}\,\Dop_x
  \;+\; \sum_{\nu=1}^{N}\psi^{\nu}_{xs},
\qquad
(\psi^{\nu}_{xs})^{n} \;=\; b^{\nu}_{xs}\,(\psi^{\nu}_{xs})^{n-1}
  \;+\; a^{\nu}_{xs}\,\bigl(\Dop_x\bigr)^{\,n-\frac12},
\label{eq:psi}
\end{equation}
\begin{equation}
b^{\nu}_{xs} = \exp\Bigl[-\Bigl(\tfrac{d^{\nu}_{xs}}{\kappa_{xs}}
   +\alpha^{\nu}_{xs}\Bigr)\dt\Bigr],
\qquad
a^{\nu}_{xs} = \frac{d^{\nu}_{xs}}
  {\kappa_{xs}\bigl(d^{\nu}_{xs}+\kappa_{xs}\alpha^{\nu}_{xs}\bigr)}
  \,\bigl(b^{\nu}_{xs}-1\bigr),
\label{eq:ab}
\end{equation}
and $\tDop^{\mathsf{T}}_{x,s}$ is built in the same way
from the transpose. The
conventional derivative is the case $\kappa\equiv1$, $N=0$.

\section{Stencil re-optimization at the discrete symbol}
\label{sec:stencils}
This section examines a set of existing and new candidate stencils.
The coefficients are first solved again, at fixed support, for the
operating band and for the dimension they run in. The support is then
extended with a second diagonal class, and its computational cost is
weighed against the gain in accuracy. Because the computation scales as
$\ppw^{4}$, a scheme that keeps its accuracy on even a slightly coarser
grid can bring large gains in efficiency. The support, meaning the
half-width $M$ and the rhombus classes that Eq.~(\ref{eq:Dop}) includes,
sets the number of memory accesses for each cell at each step, whereas
the coefficients add no cost at run time. %

Accuracy and stability both follow from a plane wave
$p\propto\exp[i(\bm{k}\!\cdot\!\bm{x}-\omega t)]$ with $\bm{k}=k\bm{n}$.
Substituted into the linear, lossless, identity-stretch form of
Eqs.~(\ref{eq:updu})--(\ref{eq:updp}), which are given in
\S\ref{sec:update}, it gives the exact dispersion
relation of the scheme,
\begin{equation}
\sin\!\Bigl(\frac{\omega\dt}{2}\Bigr) = r\,\bar S(k\dx,\bm{n}),
\qquad
\bar S = \sqrt{\textstyle\sum_j S_j^{\,2}},
\label{eq:symbol}
\end{equation}
\begin{equation}
S_j \;=\; \sum_{m=0}^{M-1} a_m
   \sin\!\bigl[(m+\tfrac12)\,k\dx\,n_j\bigr]
 \;+\; 2\,d_{22}\,\sin\!\Bigl(\frac{k\dx\,n_j}{2}\Bigr)
   \sum_{l\neq j}\cos\bigl(k\dx\,n_l\bigr).
\label{eq:Sj}
\end{equation}
Here $S_j$ is the symbol of the axis-$j$ derivative and $n_j$ is the
component of the unit propagation direction $\bm{n}$ along
axis $j$. The dimension enters Eq.~(\ref{eq:Sj}) only through
the rhombus term, whose sum over the other axes $l\neq j$ has one
term in two dimensions and two in three. A $d_{22}$ fitted in one dimension
therefore has the wrong weight in the other, which is the subject of
\S\ref{sec:st-bias}. Equation~(\ref{eq:symbol}) has a
real $\omega$ only while $|r\bar S|\le1$, so the scheme is stable if and
only if
\begin{equation}
r \cdot \max_{k\dx\le\pi,\;\bm{n}} \bar S(k\dx,\bm{n}) \;\le\; 1 .
\label{eq:stab}
\end{equation}
The stability limit therefore depends on the stencil coefficients and
is not a fixed Courant number, and a coefficient set that is accurate in
band can be unstable out of band. Appendix~\ref{sec:symbol} gives the
derivation and its verification against the leapfrog eigenphase.
All candidate stencils in this section are fitted to that symbol, and
they differ only in what is held fixed during the fit
(Table~\ref{tab:st-versions}). The modelled computational
scaling of the stencils is compared with measurements in
\S\ref{sec:st-rhombus}.

\begin{table}[htbp]
\centering\small
\begin{tabular}{@{}lllp{0.42\textwidth}@{}}
\toprule
coefficient set & $d$ & support & role \\
\midrule
Tan--Huang $M{=}8$ & 2 & $8{+}(1,1)$ & Tan--Huang set~\cite{tanhuang2014}, used in 2D \\
true-3D $M{=}8$ & 3 & $8{+}(1,1)$ & solved for $d{=}3$ over the unchanged band, used in 3D \\
broad-band $M{=}6$ & 2, 3 & $6{+}(1,1)$ & broad-band replacement (Appendix~\ref{sec:st-supp}) \\
two-class $M{=}8$ & 3 & $8{+}(1,1),(2,2)$ & joint fit (\S\ref{sec:st-rhombus}) \\
retuned (per band) & 2, 3 & unchanged & identifies $5.75~\ppw$ at fixed support, $4.50$ with the added class \\
$M{=}4$ & 2 & $4{+}(1,1)$ & raises the required $\ppw$ \\
$M{=}16$ & 2 & $16{+}(1,1)$ & unstable, $r\bar S_{\max}{=}172$, above the bound of $1$ \\
\bottomrule
\end{tabular}
\caption{Coefficient sets solved for this study.
\emph{True-3D} is the dimension-consistent set of \S\ref{sec:st-bias}
for the unchanged band, and \emph{retuned} denotes sets solved for a
specific operating band and used only in this study.
Table~\ref{tab:st-retune} gives the quantities. The
stability quantity $r\bar S_{\max}$ is the left side of
Eq.~(\ref{eq:stab}) and must not exceed $1$.}
\label{tab:st-versions}
\end{table}

\subsection{Band retuning at fixed support}
\label{sec:st-retuning}
The scheme has two possible error metrics. Numerical dispersion is a
phase-velocity error that accumulates linearly with distance. At
$8~\ppw$ the Tan--Huang stencil has a phase error of $0.031^{\circ}$ per
wavelength, which is significant after
fifty wavelengths, a path length relevant to ultrasound imaging and therapy.
Dissipation would be the second metric, but it is absent by
construction. With real coefficients, Eq.~(\ref{eq:symbol}) has a real
$\omega$ wherever Eq.~(\ref{eq:stab}) holds, so the per-step
amplification modulus is exactly one throughout the stable range. The
accuracy measurements here therefore focus on the
phase, and at fixed support the stencil coefficients are the only design
freedom left. %

Inverting Eq.~(\ref{eq:symbol}) gives the numerical phase velocity,
\begin{equation}
\frac{c_{\mathrm{num}}(k,\bm{n})}{c}
= \frac{2\arcsin\!\bigl[r\,\bar S(k\dx,\bm{n})\bigr]}{r\,k\dx},
\qquad k\dx = \frac{2\pi}{\ppw},
\label{eq:cnum}
\end{equation}
and to estimate the numerical dispersion we measure the phase a plane wave
accumulates over fifty wavelengths,
\begin{equation}
\Delta\phi(k,\bm{n}) \;=\; 360^{\circ}\times 50 \times
\Bigl[\,\frac{c_{\mathrm{num}}(k,\bm{n})}{c} - 1 \,\Bigr],
\label{eq:st-phi}
\end{equation}
which is negative when the numerical wave runs slow. Let $\Phi(\ppw)$ be
$|\Delta\phi|$ maximized over $0^{\circ}$--$45^{\circ}$ and over a band of
$\pm50\%$ about the fundamental at $r{=}0.2$, and let
$\ppw_{\mathrm{req}}$ be the coarsest grid that keeps $\Phi$ within a
tolerance at all finer grids. The tolerance is the value of $\Phi$ for the
Tan--Huang $M{=}8$ stencil at $8~\ppw$, which is $2.08^{\circ}$ in the
quasi-linear band, and we refer to that configuration as the baseline and
to its $\Phi$ as the baseline error. Because the computation scales as
$\ppw^{4}$, the cost relative to the baseline is
$F\,(\ppw_{\mathrm{req}}/8)^{4}$, where $F$ is the per-step factor
(Table~\ref{tab:st-retune}). 

\begin{figure}[htbp]
\centering
\includegraphics[width=\textwidth]{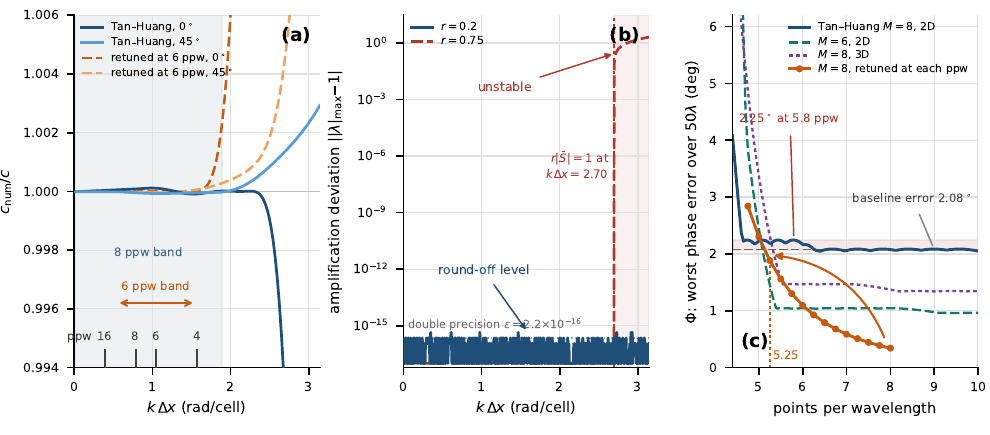}
\caption{Numerical dispersion and dissipation at $r = 0.2$.
\textbf{(a)} Numerical phase velocity $c_{\mathrm{num}}/c$ as a function of
$k\dx$ for the Tan--Huang $M{=}8$ 2D stencil at $0$ and $45^{\circ}$
(solid) and for the same width solved again on the $6$-$\ppw$ band
(dashed). Shading marks the $8$-$\ppw$ design band and the ticks mark the
operating wavenumbers for $16$, $8$, $6$ and $4~\ppw$.
\textbf{(b)} Deviation of the per-step amplification modulus from one,
$||\lambda|_{\max}-1|$, at the worst angle, for $r=0.2$ and for the
supercritical case $r = 0.75$.
\textbf{(c)} $\Phi(\ppw)$, the worst accumulated phase error over
$50\lambda$, for the $M{=}8$ and $M{=}6$ 2D stencils, the
true-3D $M{=}8$ stencil over the octant, and the $M{=}8$ stencil solved
again for each operating point.}
\label{fig:st-mdisp}
\end{figure}

Figure~\ref{fig:st-mdisp}(a) shows the phase-velocity error of the
candidate coefficient sets, panel (b) shows the per-step amplification, and
panel (c) shows the worst phase error over $50\lambda$ as a function of
$\ppw$. In panel (b) the amplification modulus departs from one only at
round-off within the stable range. In panel (c) the worst in-band error
of the Tan--Huang stencil is $2.25^{\circ}$ near $5.8~\ppw$. A full wavenumber-angle map is given in the appendix
(Fig.~\ref{fig:st-process}). Figure~\ref{fig:st-payoff}(a--c) shows the
candidate stencils, and Fig.~\ref{fig:st-payoff}(d) compares each candidate
support with the baseline $M{=}8$ stencil. Retuning at the same $M{=}8$
support changes the coefficients and leaves the support and its cost
unchanged. In this two-dimensional analysis it
lowers $\ppw_{\mathrm{req}}$ from $8.0$ to $5.25$
(Fig.~\ref{fig:st-mdisp}c), which is a factor of $0.185$ in computation,
and the retuned coefficient set remains stable. Under the
three-dimensional objective of \S\ref{sec:st-rhombus} the same retuning
gives $5.75~\ppw$, which is the value used in the rest of the paper. Changing the stencil width
does not lower the required $\ppw$ further. The $M{=}6$ stencil requires
the same $5.25~\ppw$ as $M{=}8$, the $M{=}4$ stencil requires
$6.25~\ppw$, and the $M{=}16$ solution that nominally reaches $5.25~\ppw$
is unstable because it exceeds the bound of Eq.~(\ref{eq:stab}) by two
orders of magnitude.

\begin{table}[htbp]
\centering\small
\begin{tabular}{llcccc}
\toprule
regime (baseline error) & quantity & $M{=}4$ & $M{=}6$ & $M{=}8$ & $M{=}16$ \\
\midrule
wide-angle quasi-linear  & $\ppw_{\mathrm{req}}$ & 6.25 & 5.25 & 5.25 & (5.25) \\ %
($2.08^{\circ}$)         & $r\bar S_{\max}$      & 0.31 & 0.31 & 0.31 & \textbf{172} \\ %
                         & $F$ (per step, 3D)    & 0.84$^{*}$ & 0.93$^{*}$ (0.873) & 1.00 & 1.73$^{*}$ \\ %
                         & relative cost         & 0.313 & 0.172 & 0.185 & --- \\ %
\midrule
on-axis only             & $\ppw_{\mathrm{req}}$ & 5.75 & 4.25 & 3.75 & 3.25 \\ %
                         & $r\bar S_{\max}$      & \textbf{91.5} & \textbf{1.95} & \textbf{7.84} & \textbf{1.16} \\ %
                         & relative cost         & --- & --- & --- & --- \\ %
\midrule
nonlinear, band through  & $\ppw_{\mathrm{req}}$ & 10.0 & 8.75 & 8.5 & 8.5 \\ %
2nd harmonic ($2.18^{\circ}$) & $r\bar S_{\max}$ & 0.31 & 0.31 & 0.31 & \textbf{9.7} \\ %
                         & relative cost         & 2.05 & 1.33 & 1.27 & --- \\ %
\bottomrule
\end{tabular}
\caption{Band retuning for each stencil half-width $M$, with one rhombus class
and $r{=}0.2$. The relative cost is $F\,(\ppw_{\mathrm{req}}/8)^{4}$.
$r\bar S_{\max}$ is the left side of Eq.~(\ref{eq:stab}), and bold entries
exceed $1$. The required $\ppw$ are those of the two-dimensional
analysis. No cost is given for an unstable coefficient set. Starred
per-step factors are estimates, and the measured value for $M{=}6$ is
given in parentheses.}
\label{tab:st-retune}
\end{table}

Table~\ref{tab:st-retune} compares coefficient sets at equal
accuracy. Each entry is a coefficient set solved
for its own operating band, so the table gives a modelled cost and does
not measure the speed-up directly. %
The broad-band $M{=}6$ stencil (Table~\ref{tab:st-versions}) has two
fewer taps per axis and a smaller worst-case error over the published
band, but it does not allow a
coarser grid (Appendix~\ref{sec:st-supp}). A wider stencil does not allow a
coarser grid in the other two regimes of Table~\ref{tab:st-retune}
either.
Restricting the objective and the error measure to on-axis propagation, which is
the case a long axis stencil should favour, gives the largest nominal
gains, but the resulting schemes are unstable because the restriction
removes the angular constraint that stabilizes the fit. The $(1,1)$
rhombus class determines the low-$\ppw$ limit at wide angles
(Fig.~\ref{fig:st-payoff}).

\subsection{Dimension-consistent coefficient tables}
\label{sec:st-bias}

The coarser grid of \S\ref{sec:st-retuning} is usable only if it is
valid in more than one dimension. A coefficient set is solved against
one dimension and gives the correct bulk sound speed in that dimension
alone. The rhombus class, for example, contributes once per transverse
direction, so in three dimensions each velocity component applies it in
both transverse planes and $d_{22}$ has twice the weight it was
fitted with (Fig.~\ref{fig:st-geometry}b). Taking $k\dx\to0$ in Eq.~(\ref{eq:Sj}) gives the
condition a coefficient set must satisfy to give the correct bulk sound
speed,
\begin{equation}
\sum_{m=0}^{M-1} a_m\bigl(m+\tfrac12\bigr) \;+\; (d-1)\,d_{22}
\;=\; \tfrac12 ,
\label{eq:slope}
\end{equation}
where $d$ is the dimension. The condition differs between two and three
dimensions, so a coefficient set can satisfy only one of them and stencil
coefficients are dimension-specific. %
Table~\ref{tab:st-dimbias} compares a $d{=}2$ coefficient set used in a
$d{=}3$ solver with the dimension-specific set, and the prediction from
the symbol agrees
with the GPU measurement to $0.004$ and $0.011$ percentage points. For a
$d{=}2$ coefficient set in a $d{=}3$ solver the low-$k$ phase velocity is
Eq.~(\ref{eq:slope}) with the wrong
multiplicity,
\begin{equation}
\frac{c_{\mathrm{num}}}{c}\biggr|_{k\dx\to0}
\;=\; 2\Bigl[\sum_{m=0}^{M-1} a_m(r)\bigl(m+\tfrac12\bigr)
      \;+\; 2\,d_{22}(r)\Bigr],
\label{eq:st-bias3d}
\end{equation}
which is $1+2d_{22}(r)$ to leading order.

\begin{table}[htbp]
\centering\small
\begin{tabular}{lccc}
\toprule
low-$k$ bulk-speed bias & water ($r{=}0.2$) & bone ($r{=}0.4$) & differential \\
\midrule
$d{=}2$ coefficients in a $d{=}3$ solver, Eq.~(\ref{eq:st-bias3d}) & $+0.415\%$ & $+1.650\%$ & $+1.236\%$ \\ %
\quad leading order $1+2d_{22}(r)$               & $+0.416\%$ & $+1.654\%$ & --- \\ %
\quad GPU measurement                            & $+0.419\%$ & $+1.661\%$ & $+1.242\%$ \\ %
\midrule
$d{=}3$ coefficients, GPU measurement            & $+0.0143\%$ & $+0.0233\%$ & $+0.0090\%$ \\ %
\quad double-precision design residual           & $0.00019\%$ & $0.00071\%$ & --- \\ %
\midrule
two-class $d{=}3$ coefficients, GPU measurement  & $+0.008\%$ & $+0.004\%$ & $-0.004\%$ \\ %
\bottomrule
\end{tabular}
\caption{Bulk sound-speed bias of a $d{=}2$ coefficient set used in a
$d{=}3$ solver, and of the dimension-specific coefficient sets used here,
with the same solvers and measurement procedure. The last row is
the two-class coefficients of \S\ref{sec:st-rhombus}.}
\label{tab:st-dimbias}
\end{table}

The offset reaches $+0.415\%$ in water at $r{=}0.2$ and $+1.650\%$ in
bone at $r{=}0.4$. Because $d_{22}$ is a polynomial in the Courant ratio
and that ratio follows the local sound speed, the offset differs between
materials in the same volume. A uniform speed error could be rescaled
away, but no adjustment of the medium definition can remove this one. It
shifts the relative arrival times of tissue and bone, which matters for
phase aberration estimation. Grid refinement does not remove the bias,
which persists to $\ppw=512$ (Appendix~\ref{sec:symbol}).

Halving $d_{22}$ would satisfy Eq.~(\ref{eq:slope}) but would lose the
angular correction the rhombus provides, so the dimension-consistent set
is obtained by solving the fit again against the $d{=}3$ symbol. The
$d{=}3$ form of Eq.~(\ref{eq:slope}) is enforced, and the angular measure
covers the full octant, because a $0$--$45^\circ$ in-plane sweep never
contains the $(1,1,1)$ diagonal.
All three-dimensional results reported here use the $d{=}3$
coefficients, whose measured residual bias is $+0.014\%$ and $+0.023\%$
(Table~\ref{tab:st-dimbias}).

Equation~(\ref{eq:slope}) constrains one scalar and leaves the rest of
the fit free, so two dimension-consistent coefficient sets are not
necessarily equal. The 2D coefficients used here are identical to the
released Tan--Huang $M{=}8$ coefficients, while the 3D coefficients are an
independently optimized set. They differ from the released
three-dimensional coefficients~\cite{fullwave25code} within the band and
satisfy the same condition.

\subsection{A second diagonal stencil class}
\label{sec:st-rhombus}
The diagonal support is a useful DRP degree of
freedom~\cite{tanhuang2014}. The cheapest addition is a second diagonal
class, the wider $\{(2,2)\}$ with coefficient $d_{32}$, which enters the
low-$k$ condition with a transverse multiplicity of six in $d{=}3$. It
lowers the required sampling from $5.75$ to $4.50~\ppw$ at a cost of
$+27\%$ per step.

The axis taps and both diagonal coefficients are fitted jointly, giving
$a_m'$, $d_{22}'$ and $d_{32}'$, and with the $d{=}3$ transverse
multiplicities $2$ and $6$ they satisfy
\begin{equation}
\sum_{m=0}^{M-1} a_m'\bigl(m+\tfrac12\bigr) \;+\; 2\,d_{22}' \;+\; 6\,d_{32}' \;=\; \tfrac12 .
\label{eq:st-slope2}
\end{equation}

Under the three-dimensional objective built on the implemented symbol,
retuning on the single-class support requires $5.75~\ppw$ for both
$M{=}8$ and $M{=}6$. The second class lowers the requirement to
$4.50~\ppw$, four classes to $4.00$, and a body-diagonal $(1,1,1)$ class
only to $5.50$, a gain that is too small to justify an additional class.
The same $2.08^{\circ}$ baseline error is used as before, so the two- and
three-dimensional studies can be compared.

Table~\ref{tab:st-net} summarizes the cost measured on one GPU (RTX
A6000, \SI{48}{GB}), which is the device used for all timings in this
paper. With the per-step
factor $F{=}1.269$, measured with the same thread-block shape for both
stencils, the $\ppw^{4}$ law predicts a $7.9\times$ speed-up.
A measurement of the whole simulation in that configuration gives $3.90\times$, so
model and measurement differ by about a factor of two, and
\S\ref{sec:composed} accounts for the difference.

\begin{table}[htbp]
\centering\small
\begin{tabular}{lcccccc}
\toprule
configuration & $\ppw$ & grid & steps & wall & measured & modelled \\
\midrule
true-3D $M{=}8$, one class & 8.00 & $232^3$ & 800 & \SI{1.99}{s} & $1.00\times$ & $1.00\times$ \\ %
true-3D $M{=}8$, one class  & 5.75 & $180^3$ & 575 & \SI{0.86}{s} & $2.33\times$ & $3.7\times$ \\ %
true-3D $M{=}8$, two classes & 4.50 & $150^3$ & 450 & \SI{0.51}{s} & $3.90\times$ & $7.9\times$ \\ %
\bottomrule
\end{tabular}
\caption{Modelled and measured speed-up of the solvers of the combined benchmark
(\S\ref{sec:composed}). The modelled column combines the per-step factor
with $\ppw^{4}$. The same physical duration is run at a fixed Courant
ratio, so the step count falls with $\ppw$ along with the cell count in
all three dimensions. The boundary region is $20$ cells deep in the first
row and $21$ in the other two, and it occupies $43\%$, $55\%$ and $63\%$
of the cells in the three rows.}
\label{tab:st-net}
\end{table}

The two-class scheme is stable and accurate, but its range of use is
narrow. In the nonlinear regime the second harmonic must be resolved, and
that requirement determines the $\ppw$ for any stencil
(Table~\ref{tab:st-retune}). A four-class support, which adds the mixed offsets
$\{(1,2),(2,1)\}$ and $\{(1,3),(3,1)\}$ in all three coordinate planes to
the two classes above, has a higher modelled speed-up of $10.3\times$. We
did not implement it, because the broader support lowers the efficiency
of the GPU kernel (Appendix~\ref{sec:st-supp}).

\section{A state-free formulation of power-law attenuation}
\label{sec:splat}

The medium of \S\ref{sec:continuum} needs the causal power law of
Eq.~(\ref{eq:powerlaw}), which relaxation mechanisms reproduce quite
accurately. Fullwave~2 and 2.5 fit $\{d^{\nu},\alpha^{\nu},\kappa\}$ so
that Eq.~(\ref{eq:kcomplex}) matches a complex wavenumber that includes
the power law and its Kramers--Kr\"onig dispersion~\cite{fullwave2,fullwave25}. A much simpler and
less accurate implementation multiplies the field by a scalar at each
time step, which avoids the heavy memory cost of the state. The operator
developed here keeps the frequency dependence of a general power law and
does not store any additional state per cell. 

\subsection{A stencil formulation without auxiliary variables}
\label{sec:update}
Here we propose a stencil approach without auxiliary variables. In 2D
it reads
\begin{align}
u^{\,n+\frac12}_{i+\frac12,j} &= \mathcal{A}_{ij}\left[
  u^{\,n-\frac12}_{i+\frac12,j}
  - \frac{\dt}{\rho_{ij}}\Bigl(1+\frac{p^{\,n}_{ij}}{K_{ij}}\Bigr)^{-1}
    \bigl(\tDop_{x,1}\, p^{\,n}\bigr)_{i+\frac12,j}\right],
\label{eq:updu}\\[2pt]
p^{\,n+1}_{ij} &= \mathcal{A}_{ij}\left[
  p^{\,n}_{ij}
  - \dt\,K_{ij}\Bigl(1+\frac{(1+2\beta_{ij})\,p^{\,n+\frac12}_{ij}}{K_{ij}}\Bigr)
    \Bigl(\bigl(\tDop_{x,2}^{\mathsf{T}} u^{\,n+\frac12}\bigr)_{ij}
        + \bigl(\tDop_{y,2}^{\mathsf{T}} w^{\,n+\frac12}\bigr)_{ij}\Bigr)\right],
\label{eq:updp}
\end{align}
where $w$ is defined like $u$ along $y$, and $\mathcal{A}(\bm{x})\le1$
is a per-cell amplitude multiplier whose calibration is described in
\S\ref{sec:absorption}. The pressure in the nonlinear factor of
Eq.~(\ref{eq:updp}) is evaluated at the half step with a linear
predictor,
$p^{\,n+\frac12}=p^{\,n}-\tfrac12\dt\,K\,\bigl(\tDop_{x,2}^{\mathsf{T}}u^{\,n+\frac12}+\tDop_{y,2}^{\mathsf{T}}w^{\,n+\frac12}\bigr)$,
so that it is centred in time with the divergence that it multiplies. In
Eq.~(\ref{eq:updu}) the pressure $p^{\,n}$ is already centred between the
two velocity levels. This scheme is the $N{=}0$ member of the family
(Appendix~\ref{sec:notation}), so it has no relaxation field. With
$\gamma_s{=}0$ the wavenumber of Eq.~(\ref{eq:kcomplex}) is real, and a
real $\kappa$ rescales the wave speed along the axis without removing
energy. The loss comes from the amplitude multiplier $\mathcal{A}\le1$
of Eqs.~(\ref{eq:updu}) and~(\ref{eq:updp}), and
there is no Kramers--Kr\"onig dispersion.

The simplest form of state-free attenuation, which stores none of
the variables of Eq.~(\ref{eq:kcomplex}), applies one per-cell
multiplier to each field once per step,
\begin{equation}
\mathcal{A}(\bm{x}) = \exp\bigl[-\alpha(f_0)\,c\,\dt\bigr].
\label{eq:aexp}
\end{equation}
It is exact at $f_0$ and, because it is a scalar, \emph{frequency-flat}.
Its relative error against the power law of Eq.~(\ref{eq:powerlaw}) is
$(f_0/f)^{y}-1$, independent of $\alpha_0$, of the grid and
of the scheme.
At $y=1.1$, for example, the second harmonic is under-attenuated by a
factor of $2^{-1.1}=0.467$. Appendix~\ref{sec:splat-supp} gives the error
for a range of exponents.

The causal dispersion of these power laws is small at these bandwidths.
Soft tissue disperses by about $0.06\%$ over the octave, far below $1\%$
at the second harmonic, and cortical bone by about $2\%$
(\S\ref{sec:discussion}). The main error of a frequency-flat scalar is
therefore in the magnitude of the attenuation, and the rest of this section
restores the frequency dependence of the magnitude without auxiliary state
variables.

\subsection{Replacement of relaxation with a state-free formulation}
\label{sec:absorption}

\begin{figure}[htbp]
\centering
\includegraphics[width=\textwidth]{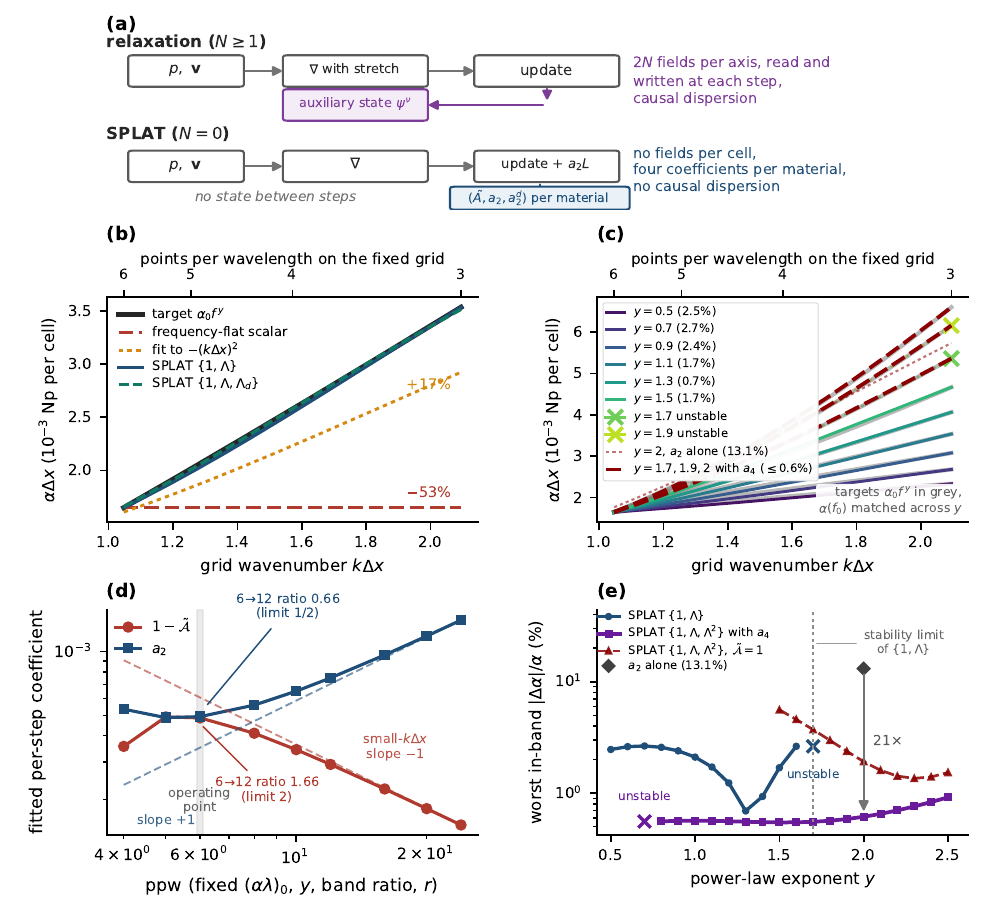}
\caption{ \textbf{(a)} Implementation requirements of relaxation and
of SPLAT.
\textbf{(b)} Measured $\alpha$ across the octave at the operating point of
\S\ref{sec:splat-fit}, for the frequency-flat scalar of Eq.~(\ref{eq:aexp}), a
fit to the continuum symbol $-(k\dx)^2$,
and the proposed SPLAT symbol-matched fits.
\textbf{(c)} The same fit across exponents $y = 0.5$ to $1.9$ in steps
of $0.2$, with the fits that include $a_4$ shown as dashed dark red
lines and the fit with $a_2$ alone at $y = 2$ as a faint dotted line.
\textbf{(d)} The scaling law of Eq.~(\ref{eq:splat-scaling}) plotted at
fixed nondimensional groups on logarithmic axes, with its small-$k\dx$
asymptotes.
\textbf{(e)} Range of exponents for each basis. Each curve is drawn only
where the fit is stable, and a cross marks where it first becomes
unstable.
}
\label{fig:splat}
\label{fig:splat-scaling}
\end{figure}

Frequency-dependent decay needs a gain that depends on $\bm{k}$, and we
restrict it here to local spatial support. The result is a symmetric,
and therefore zero-phase, spatial filter whose per-step gain is fitted
to the power law at the discrete symbol of the stencil operator. We
call it \emph{symbol-matched power-law attenuation} (SPLAT), and it
replaces the frequency-flat scalar of Eq.~(\ref{eq:aexp}) with
\begin{equation}
p \;\longleftarrow\; \tilde{\mathcal{A}}\,p \;+\; a_2\,(L p)
    \;+\; a_4\,(L^{2} p) \;+\; a_2^{d}\,(L_d\,p),
\label{eq:splat}
\end{equation}
where $L$ is the compact $(2d{+}1)$-point Laplacian, $L^{2}$ the
biharmonic it generates, and $L_d$ the diagonal counterpart of $L$ on
the coordinate planes.
$\tilde{\mathcal{A}}$ is the frequency-independent part of the operator,
the counterpart of the scalar $\mathcal{A}$ of Eq.~(\ref{eq:aexp}).
The coefficient $a_2$ weights the compact Laplacian and supplies the
frequency dependence, $a_2^{d}$ weights the diagonal Laplacian and
controls the angular dependence, and $a_4$ weights the biharmonic and
widens the range of exponents the fit can reach
(\S\ref{sec:splat-cost}). By default $a_4$ is zero, so unless labelled
otherwise SPLAT uses the
three-term form. The general formulation gives a wavenumber-dependent
per-step modal gain,
\begin{equation}
G(\bm{k}) = \tilde{\mathcal{A}} + a_2\,\Lambda(\bm{k})
          + a_4\,\Lambda(\bm{k})^{2} + a_2^{d}\,\Lambda_d(\bm{k}),
\qquad
\Lambda = -4\sum_j \sin^2\!\Bigl(\frac{k_j\dx}{2}\Bigr),
\label{eq:gain}
\end{equation}
\begin{equation}
\Lambda_d = -4\sum_{i<j}\left[
  \sin^2\!\Bigl(\frac{(k_i+k_j)\dx}{2}\Bigr)
+ \sin^2\!\Bigl(\frac{(k_i-k_j)\dx}{2}\Bigr)\right].
\label{eq:lapd}
\end{equation}
Its coefficients are fitted per material so that $G$ matches the
target decay of Eq.~(\ref{eq:splat-T}) over the resolved band, at the
numerical wavenumber of Eq.~(\ref{eq:symbol}) and with $\Lambda$
evaluated as the discrete symbol there. At low $\ppw$ the discrete
symbol and $-k^2$ differ by tens of percent, and calibrating on the
discrete symbol accounts for that difference. Because $\Lambda$ depends
on direction as well as on $|\bm{k}|$, $L_d$ is needed for an
approximately isotropic absorber in the band. Applying the operator to
$p$ alone halves the cost. The amplification matrix then has
determinant exactly $G$ and modal amplitude $\sqrt{G}$, and the fit
targets $T^2$ (\S\ref{sec:splat-fit}).
Figure~\ref{fig:splat}(a) compares the calibrated SPLAT implementation
with relaxation. Relaxation advances $2N$ memory fields per axis that
persist between steps, and this persistent state provides the
causal dispersion. SPLAT uses four coefficients per material and does not
store any state per cell.

\subsection{Nondimensional scaling}
\label{sec:splat-scaling}
The calibration is fitted to a general power law,
whose per-step decay is
\begin{equation}
T(f) \;=\; \exp\bigl[-\alpha(f)\,c\,\dt\bigr],
\label{eq:splat-T}
\end{equation}
and it can be written without dimensional quantities. With $\dt = r\dx/c$, the exponent of Eq.~(\ref{eq:splat-T})
is
\begin{equation}
-\ln T(f) \;=\; \frac{r}{\ppw}\,(\alpha\lambda)_{0}\,
\Bigl(\frac{f}{f_0}\Bigr)^{\!y},
\qquad (\alpha\lambda)_{0} = \alpha(f_0)\,\lambda_0 .
\label{eq:splat-scaling}
\end{equation}
The medium therefore enters the calibration only through the
attenuation per wavelength $(\alpha\lambda)_{0}$ and the exponent $y$,
the grid through $(r,\ppw,M,d)$, and the band through its ratio. At
$y=1$, for example, a $1$~MHz wave in a $0.5$~dB/MHz/cm medium sees
exactly the same per-step attenuation as a $100$~MHz wave at the same
$\ppw$, both at $(\alpha\lambda)_{0} = 8.86\times10^{-3}$~Np, because
$\alpha(f_0)$ rises with $f_0$ exactly as $\lambda_0$ falls. The
sampling places the fitted band on the grid axis at $k\dx \simeq
(2\pi/\ppw)(f/f_0)$. Coarsening therefore moves the band toward the
zone edge, where $\Lambda$ departs from $-(k\dx)^2$. In the
small-$k\dx$ limit the fit separates into
$(1{-}\tilde{\mathcal{A}})\propto r(\alpha\lambda)_0/\ppw$ and
$a_2 \propto r(\alpha\lambda)_0\,\ppw$, and Fig.~\ref{fig:splat}(d)
plots both coefficients against $\ppw$ at fixed groups together with
those asymptotes. Halving the sampling from $12$ to $6~\ppw$ changes $(1{-}\tilde{\mathcal{A}})$ by a factor
of $1.66$ instead of the limiting $2$, and $a_2$ by $0.66$ instead of
$1/2$, which shows how far the $6$-$\ppw$ fit is from the continuum
limit.
\subsection{Calibration at the discrete symbol}
\label{sec:splat-fit}

Calibration solves $G(\bm{k}(f_i)) = T(f_i)^2$ at as many match points
$f_i$ as the basis has coefficients, so the system is square and the fit
is exact at each of them. For $\{1,\Lambda\}$ the coefficients are
$\tilde{\mathcal{A}}$ and $a_2$, and the match points are the two band
edges,
\begin{equation}
\begin{pmatrix}
1 & \Lambda\bigl(\bm{k}(f_{\mathrm{lo}})\bigr) \\[2pt]
1 & \Lambda\bigl(\bm{k}(f_{\mathrm{hi}})\bigr)
\end{pmatrix}
\begin{pmatrix} \tilde{\mathcal{A}} \\[2pt] a_2 \end{pmatrix}
\;=\;
\begin{pmatrix} T(f_{\mathrm{lo}})^{2} \\[2pt] T(f_{\mathrm{hi}})^{2} \end{pmatrix},
\label{eq:splat-solve}
\end{equation}
which is one $2\times2$ linear solve per material, with $\Lambda$
evaluated at the numerical wavenumber of Eq.~(\ref{eq:symbol}).
Adding $a_4$ makes the system $3\times3$, with the third match point at
the geometric mid-band $f_{\mathrm{m}} = \sqrt{f_{\mathrm{lo}}f_{\mathrm{hi}}}$,
\begin{equation}
\begin{pmatrix}
1 & \Lambda_{\mathrm{lo}} & \Lambda_{\mathrm{lo}}^{2} \\[2pt]
1 & \Lambda_{\mathrm{m}}  & \Lambda_{\mathrm{m}}^{2}  \\[2pt]
1 & \Lambda_{\mathrm{hi}} & \Lambda_{\mathrm{hi}}^{2}
\end{pmatrix}
\begin{pmatrix} \tilde{\mathcal{A}} \\[2pt] a_2 \\[2pt] a_4 \end{pmatrix}
\;=\;
\begin{pmatrix} T(f_{\mathrm{lo}})^{2} \\[2pt] T(f_{\mathrm{m}})^{2} \\[2pt]
T(f_{\mathrm{hi}})^{2} \end{pmatrix},
\qquad
\Lambda_i \equiv \Lambda\bigl(\bm{k}(f_i)\bigr).
\label{eq:splat-solve-a4}
\end{equation}
The square
on $T$ is the exact determinant identity of \S\ref{sec:absorption}, with
no weak-damping approximation.

We illustrate the fit in detail at one operating point, which by the
scaling of \S\ref{sec:splat-scaling} represents any medium and grid with
the same dimensionless groups. It is soft tissue ($c=\SI{1540}{m/s}$,
$\alpha_0 = 0.5\ \si{dB.MHz^{-\mathit{y}}.cm^{-1}}$, $y=1.1$) over one
octave $[f_0,2f_0]$ with $f_0=\SI{3}{MHz}$, $\ppw=6$ at $f_0$ and
$\ppw = 3$ at $2f_0$, $r=0.30$ and $M=8$, with
a design direction of \SI{22.5}{\degree} in 2D.
Figure~\ref{fig:splat}(b) shows $\alpha$ across the octave
at that operating point. The frequency-flat scalar of Eq.~(\ref{eq:aexp}) under-attenuates the
band top by $53\%$, and a fit based on the continuum symbol $-(k\dx)^2$
instead of the discrete one overshoots it by $17\%$, which is the error
the symbol-matched calibration removes. Panel (c) repeats the fit
across exponents. Six exponents give a stable fit, with worst in-band
errors of $0.7$ to $2.7\%$, while $y = 1.7$, $1.9$ and $2$ cannot be
reached in this basis. With $a_4$ all three reach $0.6\%$ or better,
whereas $a_2$ alone reaches $13.1\%$ at $y = 2$. Panel (e) shows the range
of exponents for each basis. Both
panels show the accuracy in band only, which overstates the benefit of
$a_4$. For $y<2$ a positive $a_4$ increases the gain again above the band,
and the range over which it does so widens as the band top is better
resolved. The peak gain reaches $1.0081$, $1.0294$ and $1.0662$ at band
tops of $6$, $8$ and $10~\ppw$, which corresponds to a growth of $+35$,
$+126$ and $+278$~dB per $10^3$ steps (Appendix~\ref{sec:splat-iso}). The
growth rates measured in the solver with these coefficients are $+34.5$,
$+120$ and $+273$~dB per $10^3$ steps. Monotonicity is lost
once the band top reaches $3.5~\ppw$, so $a_4$ can be used at this
operating point, where the band top is $3~\ppw$, but not at any finer
one. For this reason $a_4$ is not applied by
default.
\subsection{Computational cost}
\label{sec:splat-cost}

The attenuation coefficients do not require any additional per-cell state, and they
only need four single-precision values per material
($\tilde{\mathcal{A}}, a_2, a_4, a_2^d$).
Attenuation can vary in $\alpha_0$ and in $y$, even across a region of uniform mechanics.
For the thermoviscous case, $y = 2$, and for any exponent above the
limit of the $\{1,\Lambda\}$ fit near $y \approx 1.70$, the preferred
calibration is the four-coefficient option,
which fits $\tilde{\mathcal{A}}$, $a_2$, $a_4$ and
$a_2^d$ together by minimizing the worst relative error over band and
angle. This fit is constrained so that the gain $G$ stays between zero
and one over the whole wavenumber range, so it does not have the growth
of the unconstrained three-coefficient fit. At $y=2$ its error is $2.0\%$ in 2D and $4.3\%$ in 3D. The biharmonic $\Lambda^2$, whose effective exponent
over this band is above three, provides the steepness that is missing from the $\{1,\Lambda\}$ terms, and the diagonal Laplacian $\Lambda_d$ provides the angular
freedom.
Calibrations of the simpler implementations are described in Appendix~\ref{sec:splat-alt}. Table~\ref{tab:splat-cost} characterizes the computational overhead of the attenuation operators. The $\{1,\Lambda\}$ form adds $0.9\%$ per step in 2D, the default three-dimensional form adds $3.4\%$, and the four-coefficient form adds $6.56\%$ in 2D and $7.2\%$ in 3D.

\section{Absorbing boundaries without auxiliary fields}
\label{sec:boundaries}

The attenuation operator of \S\ref{sec:splat} does not store any state
per cell, and the absorbing layer at the edge of the grid should remove
outgoing energy under the same constraint. We consider three types of
absorbing layer, which are described in \S\ref{sec:bcsymbol}. They
are the amplitude taper on $\mathcal{A}$ (Eq.~\ref{eq:sponge}), the real
per-axis stretch $\kappa_{js}$ (Eq.~\ref{eq:stretch}), and the same
stretch with $N\ge1$ memory fields restored. The three types occupy
different numbers of cells, so each is compared according to the number
of cells it occupies. A sponge
of width $n_{\mathrm{bdy}}$ occupies $n_{\mathrm{bdy}} + M$ cells
per side, where $M$ is the stencil half-width and the outer $M$ cells
are never updated. A stretched or C-PML layer
of depth $n_{\mathrm{pml}}$ occupies $n_{\mathrm{pml}} + M + 1$.
An $n_{\mathrm{bdy}}{=}16$ sponge and an $n_{\mathrm{pml}}{=}12$ layer
therefore occupy $24$ and $21$ cells. The truncation loss is the residual energy at a
receiver when the domain is truncated, relative to an unbounded simulation
on the same grid. All reported values are for a source position that was
not used in the optimization.
\subsection{The absorbing boundary as a weighted stretch}
\label{sec:bcsymbol}

The removal of outgoing energy can be expressed with Eq.~(\ref{eq:stretchdef}), with weights that vary from material identity in the interior to their full value at the outer edge. In its boundary layer Fullwave~2, for example, uses the $N=1$ setting, which is exactly equivalent to a convolutional PML. Here we propose a state-free formulation and thus $N=0$. 
The first type of layer is a $\sin^2$ taper over the boundary layer,
\begin{equation}
\mathcal{A} \;\longleftarrow\; \mathcal{A}\cdot
\prod_{\text{axes}} \sin^2\!\Bigl(\frac{\pi}{2}\,
\frac{b-1}{n_{\mathrm{bdy}}}\Bigr),
\qquad b = 1,\dots,n_{\mathrm{bdy}},
\label{eq:sponge}
\end{equation}
so the boundary needs no additional state and no additional
arithmetic, because it reuses the multiplier the absorption already
applies. The taper scales
$p$ and $\bm{v}$ alike and preserves the local impedance $\sqrt{K\rho}$
exactly. The residual reflection of a sponge comes from oblique
incidence and from discrete scattering by the taper gradient, which is
specific to the amplitude-multiplier form.

The second type
modifies the derivative, and it is Eq.~(\ref{eq:psi}) at $N=0$,
\begin{equation}
\tDop_{x,s} \;=\; \kappa_{xs}^{-1}(i)\,\Dop_x ,
\qquad \kappa_{xs}\ \text{real},\ \ge1,\ \text{weighted with depth},
\label{eq:stretch}
\end{equation}
which is confined to the boundary layer, and
$\kappa\equiv1$ recovers the unstretched scheme exactly.
Because the stretch is real it cannot absorb directly. It rescales the discrete symbol with depth, and a layer with $\kappa\ge1$ lowers the local phase velocity by Eq.~(\ref{eq:Sstretch}),
so outgoing energy takes more steps to cross and accumulates more of the
decay from $\mathcal{A}$. The optimized boundary therefore consists of a
stretch profile and a taper, which are optimized together on the
discrete symbol, because the textbook profile, which is designed from a
continuum reflection integral, is inaccurate at low $\ppw$. The third
type is the same stretch with the memory fields of Eq.~(\ref{eq:psi})
at $N\ge1$, which is the C-PML.
\begin{figure}[htbp]
\centering
\includegraphics[width=0.92\textwidth]{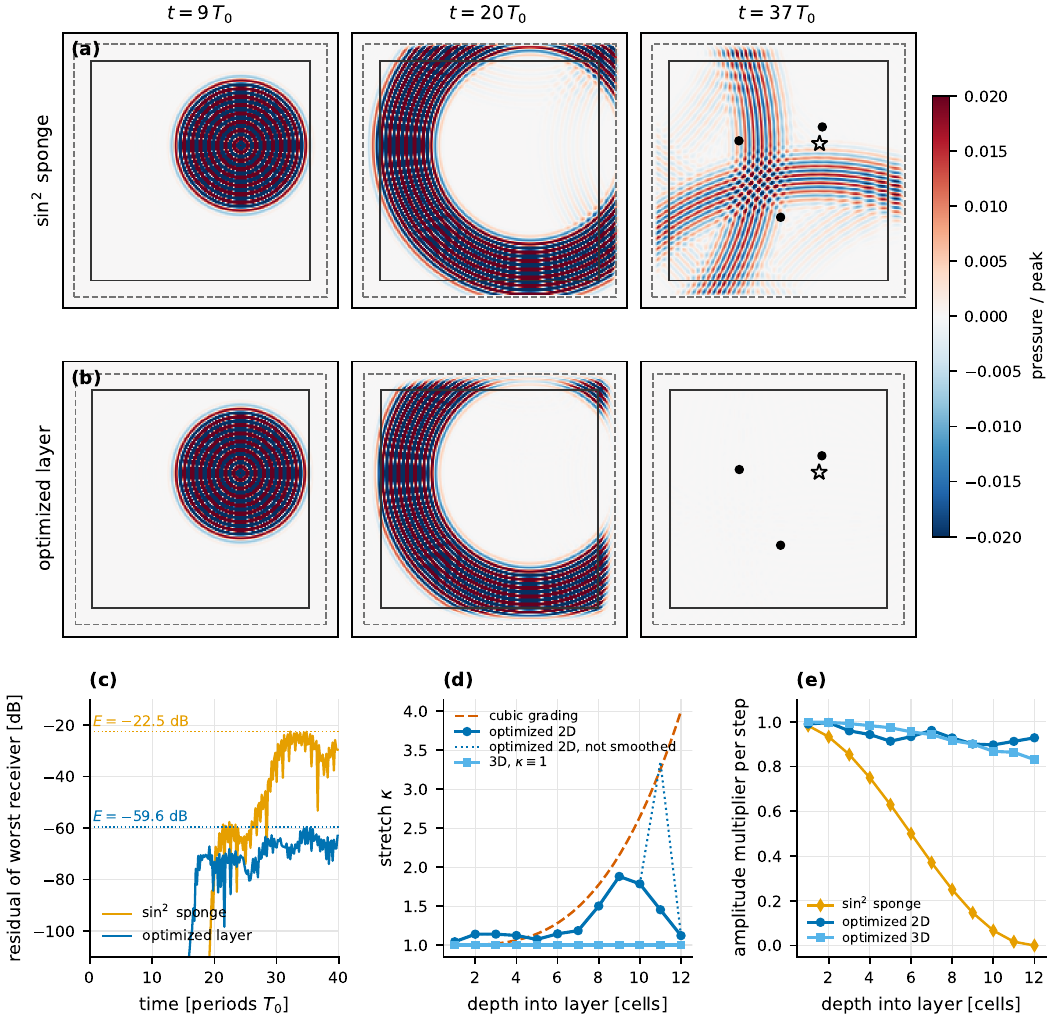}
\caption{\textbf{(a)} Pressure field in the two-dimensional test domain
with the $\sin^2$ sponge of $n_{\mathrm{bdy}}{=}12$, at $9$, $20$ and
$37$ periods $T_0$ after the start of the burst, normalized by its peak
and clipped at $\pm0.02$. The absorbing layer lies between the solid and
the dashed squares. In the last frame the star marks the validation source
and the dots mark the three receivers. \textbf{(b)} The same frames with
the optimized layer of $n_{\mathrm{pml}}{=}12$. \textbf{(c)} Residual of
the worst receiver with respect to the padded reference as a function of
time, normalized by the peak of the reference. The dotted lines mark the
maximum $E$ of each curve. \textbf{(d)} Optimized stretch profiles
$\kappa$ and the cubic grading. \textbf{(e)} Per-step amplitude tapers of
the optimized layers and of the $\sin^2$ sponge.}
\label{fig:bd-gate}
\label{fig:bd-profiles}
\end{figure}

\subsection{An optimized zero-state layer}
\label{sec:bd-optimized}
Here we optimize on the zero-state $N{=}0$ case.
The acoustical field is a differentiable function of both layer parameters,
the taper on $\mathcal{A}$ and the real $\kappa_{js}$. We optimize them
jointly by gradient descent on the truncation loss itself, at the
operating $\ppw$, through the differentiable twin of the simulation described in \S\ref{sec:twin}.
Spatially the layer is then described by two profiles
of $n_{\mathrm{pml}}{=}12$ values, a stretch $\kappa_b\ge1$ and a
per-step taper $t_b$ between $0$ and $1$, one pair for each cell $b$ of
the layer counted inward from the active edge. The same two profiles are
used on every axis and on both sides of it. This gives $24$ free parameters in two
dimensions and $12$ in three, where the stretch is held at
$\kappa\equiv1$.

The loss is the squared difference between the receiver traces of the
truncated domain and those of a reference on the same grid that is padded so that reflections do not return within the recording duration. It is summed over
three receivers and two source positions, for a windowed burst at $f_0$
recorded over $40$ periods. A third source
position is not used in the optimization, and the values we report are
evaluated on it as the peak-normalized residual of the worst receiver
(Fig.~\ref{fig:bd-gate}c). The
result of the optimization, the taper on $\mathcal{A}$ and, in two
dimensions, the stretch $\kappa$, is shown in Fig.~\ref{fig:bd-profiles}(d,e).
Both optimized tapers stay near unity, whereas the sponge decays toward zero.

In two dimensions the optimized zero-state layer reaches $-59.4$~dB in
$21$ layer cells (Table~\ref{tab:bd-ladder3d}). That is $7.1$~dB better than the 16-cell sponge
($-52.3$~dB) in three fewer cells, $36.9$~dB better than the
$n_{\mathrm{bdy}}{=}12$ sponge of the same footprint, and $36.5$~dB
behind the constant-$\kappa$ C-PML of equal footprint. This value is
for the smoothed profile. A shorter optimization of $150$ iterations
reached $-51.6$~dB, and that profile is the one used in the Fullwave
solver in \S\ref{sec:tw-loop}. A longer optimization produces a sharp feature in
one cell that improves the loss by a further
$6.6$~dB for the optimization geometry and does not improve it for sources,
angles and interfaces that were not used in the optimization, so we report the
profile with that cell interpolated. The dotted curve of
Fig.~\ref{fig:bd-profiles}(d) is the profile before the interpolation.
Figure~\ref{fig:bd-gate}(a,b) shows the wavefield of the validation source,
with the sponge of the same footprint and with the optimized
layer. After the pulse has left the domain the reflection from the sponge
is visible on a color scale clipped at $2\%$ of the peak, and the
reflection from the optimized layer is not. The residual of the worst
receiver in these two runs is $-22.5$~dB for the sponge and $-59.6$~dB
for the optimized layer (Fig.~\ref{fig:bd-gate}c), which agrees with
Table~\ref{tab:bd-ladder3d} to within $0.2$~dB.\ %
In three dimensions a taper-only layer optimized in the same way reaches
$-76.0$~dB in the same $21$ cells, $30.7$~dB below the sponge of that
footprint, provided the stretch is held at $\kappa\equiv1$. In two
dimensions the optimized stretch reaches $\kappa=1.88$. Both improvements
are lower bounds, because the loss was still decreasing when the
optimization was stopped. %
\begin{table}[h]
\centering
\small
\begin{tabular}{@{}lrrr@{}}
\toprule
Family & layer cells & 2D (dB) & 3D (dB) \\
\midrule
sponge, $n_{\mathrm{bdy}}{=}12$ & $20$ & $-22.5$ & $-45.4$ \\
sponge, $n_{\mathrm{bdy}}{=}16$ & $24$ & $-52.3$ & $-48.3$ \\
sponge, $n_{\mathrm{bdy}}{=}20$ & $28$ & $-58.2$ & $-52.1$ \\
\addlinespace
optimized layer, $n_{\mathrm{pml}}{=}12$ & $21$ & $\mathbf{-59.4}$ & $\mathbf{-76.0}$ \\
\bottomrule
\end{tabular}
\caption{Truncation loss at $6\,\ppw$ for the validation source in two
and three dimensions. In three dimensions the stretch is identically $1$
and only the taper is optimized. Table~\ref{tab:bd-ladder} gives the
complete two-dimensional comparison.}
\label{tab:bd-ladder3d}
\end{table}

\section{The differentiable twin}
\label{sec:twin}

Because Eq.~(\ref{eq:DopT}) is the transpose of Eq.~(\ref{eq:Dop}), the
reverse-mode adjoint of Eqs.~(\ref{eq:updu})--(\ref{eq:updp}) is a
transposition of the forward update (\S\ref{sec:discrete}), provided
the scheme of the solver is available in differentiable form. The
differentiable twin provides that form. It reproduces the solver term
by term, including the per-zone assignment of the stencil coefficients
(\S\ref{sec:discrete}), and it reads
the same input files as the Fullwave solver.
Automatic differentiation of the GPU source is an alternative that we did
not use~\cite{enzyme}.

\subsection{Agreement with the Fullwave solver}
\label{sec:tw-parity}

The twin must compute
the same field as the Fullwave solver, so we first measure their
agreement on the receiver recording
$\mathcal{R}$ over frames $f$ and receivers $q$,
\begin{equation}
\varepsilon \;=\;
\max_{f,q}\bigl|\mathcal{R}^{\mathrm{twin}}_{fq}-\mathcal{R}^{\mathrm{solver}}_{fq}\bigr|
\;\Big/\;
\max_{f,q}\bigl|\mathcal{R}^{\mathrm{solver}}_{fq}\bigr|.
\label{eq:tw-parity}
\end{equation}
Table~\ref{tab:tw-parity} gives $\varepsilon$ for each physical term
that is tested. All values are below $10^{-6}$, with a tolerance of
$5\times10^{-6}$, and the residual comes from the single precision of
the solver. The nonlinear term of Eq.~(\ref{eq:updp}) and density
heterogeneity are tested in two dimensions only. The gradients are exact
with two exceptions. The Courant-zone index
(\S\ref{sec:discrete}) and the material index on which SPLAT depends are
piecewise constant, so the gradients are those of the scheme with both
assignments held fixed, and the assignments have to be updated as the
model changes.

\subsection{Verification of the gradients}
\label{sec:tw-ladder}

For three-dimensional problems the gradient is computed by a discrete
adjoint that was derived manually and implemented on the GPU, which is
needed for speed and not for memory. The GPU adjoint includes the SPLAT
operator with its isotropy term and the optimized absorbing layer, with
one rhombus class and without the biharmonic term of the SPLAT operator.
Table~\ref{tab:tw-ladder} lists which implementation is verified against
which reference. Without the SPLAT operator the largest error
of the five gradient fields of the GPU adjoint, relative to the
differentiable twin, is $3.16\times10^{-5}$ for $\beta$, with a
tolerance of $2\times10^{-4}$. With the SPLAT operator the gradients with
respect to the attenuation coefficients agree
with the differentiable twin to $10^{-6}$.
With the SPLAT operator and the optimized layer the $\beta$ gradient exceeds the tolerance, so
we compared it with the differentiable twin in double precision. The GPU
adjoint differs from the double-precision gradient by $3.9\times10^{-4}$
of its peak, and the single-precision twin differs from it by
$4.6\times10^{-4}$. Thus the difference in $\beta$ is the single-precision
accuracy of this gradient.

The forward pass of the differentiable twin takes $4.0$ times as long as
the solver, and a whole gradient takes $2.3$ times as long as that
forward pass. Checkpointing reduces the memory of a gradient on a
$768^{2}$ grid over $1200$ steps from $36$ to $1.4$~GB and increases its
duration by a factor of $1.66$. A gradient on the GPU consists of a forward pass, the recomputation from
checkpoints and the backward pass, and per step it takes $6.0$ times as
long as the forward solver. A whole three-dimensional gradient
on a $194^{3}$ grid over $672$ steps takes $4.4$ times as long as the
forward simulation. This ratio is lower than the ratio per step because
the fixed start-up time is a third of the duration of this short forward
simulation, so for long simulations the ratio approaches the value per
step. For a simulation of this size an iteration of a three-dimensional inversion
costs about five forward simulations.
The SPLAT operator adds $10\%$ to the duration of the adjoint per step,
or $15\%$ with its isotropy term. With the SPLAT operator in the forward
simulation and in the adjoint the whole gradient takes $4.6$ times as long
as the forward simulation, and $4.9$ times with the isotropy term.

\subsection{Verification of the optimized absorbing layer in the Fullwave solver}
\label{sec:tw-loop}

The stretch and taper profiles of the $150$-iteration optimization of
\S\ref{sec:bd-optimized} were obtained by gradient descent through the
differentiable twin, with the Adam optimizer on the
truncation residual of three receiver traces at $6\,\ppw$. On the
validation geometry the Fullwave solver gives a truncation loss of
$-51.585$~dB with these profiles, compared with $-51.57$~dB in the twin,
a difference of $0.02$~dB.

\section{Evaluation of the combined solver}
\label{sec:composed}

This section combines the changes of the preceding sections on a
single physical problem and measures their combined speed and accuracy.
The problem is a two-material impedance block in a $24\lambda$ cube
(water against $c=\SI{1600}{m/s}$, $\rho=\SI{1060}{kg.m^{-3}}$,
$\alpha_0=0.5$~\si{dB.MHz^{-1}.cm^{-1}}, $y=1.1$), driven by a
two-period Hann burst at $f_0=\SI{3}{MHz}$ and observed at three
receivers. It runs for $30\lambda/c$ at $r=0.30$ at four resolutions.
The $8$-$\ppw$ baseline uses the $12$-cell sponge and the two fast
configurations use the optimized absorbing layer of
\S\ref{sec:boundaries}. The operating point of $5.75~\ppw$ was identified
by the retuning study of \S\ref{sec:st-retuning}, and the benchmark uses
the true-3D coefficients for the unchanged band at both $8$ and
$5.75~\ppw$. Near $5.75~\ppw$ their phase error exceeds the baseline
error by $8\%$. The $16$-$\ppw$ reference is computed on a cube
that is extended by $6\lambda$ on each face, so that no boundary
reflection reaches a receiver during the simulation. The reflection of a
$12$-cell sponge at $16~\ppw$ would
otherwise be $-19.9$~dB of the peak at the receivers. The limitations of
the comparison are described in \S\ref{sec:discussion}.

\subsection{Benchmark design}

A comparison across resolutions can include errors from the source and
from the receiver placement, so these are controlled. Receivers and
material interfaces are placed at sixths of the cube, which are exactly on
the lattice and at the same physical position on all grids. The source is
also the same physical object on all grids. It
is an additive source with a Gaussian spatial weight of standard
deviation $0.25\lambda$, centred at the same physical position, and its
burst is defined in continuous time and sampled at the time step of each
grid. A source that is imposed on a fixed set of cells is not
suitable for this comparison, because the set changes with the grid.

The truncation error of each configuration is measured separately. Each
grid is run a second time on the extended cube, and the truncation error
is the largest difference between the two runs at the receivers,
normalized by the peak. It is $-24.5$~dB for the baseline with its sponge,
and $-47.6$ and $-51.3$~dB for the two fast configurations with the
optimized layer. With the sponge in place of the optimized layer the two
fast configurations give $-29.7$ and $-36.0$~dB, so the optimized layer
lowers the truncation error by $15$ to $18$~dB at these operating
points. The truncation error is evaluated over the whole recording, whereas the
comparison with the reference below excludes two periods at each end of
the recording, so the two quantities are not evaluated over the same
samples.

Accuracy is reported for the worst of the three receivers as the largest
difference between the trace and the reference, the time shift that best
aligns the two, expressed as a phase at $f_0$, and the difference of the
peak amplitudes (Table~\ref{tab:composed-acc}). As a further control, the combined
solver is run with the attenuation
and boundary terms disabled, and it reproduces the
unmodified two-class solver to within $5\times10^{-6}$.
The configurations differ in two ways beyond the grid and the stencil
(Table~\ref{tab:st-net}), and both are unfavourable to the fast
configurations. The baseline does not include the SPLAT attenuation
operator or the optimized layer, so $3.90\times$ is a speed-up of the whole
program. In addition, the
isotropized fit is unstable at $16~\ppw$, so the
reference uses the compact $\{1,\Lambda\}$ basis while both fast
configurations use $\{1,\Lambda,\Lambda_d\}$. At $16~\ppw$ the
anisotropy that distinguishes the two bases is small.

\subsection{Results}

Compared with the $8$-$\ppw$ baseline, the $5.75$-$\ppw$ configuration runs
$2.33\times$ faster and the two-class configuration at $4.50~\ppw$ runs $3.90\times$ faster
(Table~\ref{tab:st-net}). Table~\ref{tab:composed-acc} gives the agreement of each
configuration with the $16$-$\ppw$ reference. The two fast configurations
reproduce the arrival to within $2.2^{\circ}$ and $2.4^{\circ}$ of phase at
$f_0$ and the peak amplitude to within $0.8\%$ and $1.4\%$, compared with
$1.3^{\circ}$ and $0.5\%$ for the baseline. Their largest difference from
the reference is $-30.6$ and $-29.4$~dB of the peak, compared with
$-30.7$~dB for the baseline, so the coarser grids lose at most $1.3$~dB for the two-period burst.
With an eight-period burst the largest differences are $-28.4$ and
$-27.4$~dB, compared with $-29.5$~dB for the baseline.

\begin{table}[htbp]
\centering\small
\begin{tabular}{lcccccc}
\toprule
 & & \multicolumn{4}{c}{two-period burst} & eight-period \\
\cmidrule(lr){3-6}\cmidrule(l){7-7}
configuration & $\ppw$ & difference & phase & amplitude & correlation & difference \\
\midrule
true-3D $M{=}8$, one class & 8.00 & $-30.7$~dB & $1.3^{\circ}$ & $0.5\%$ & $0.9993$ & $-29.5$~dB \\
true-3D $M{=}8$, one class & 5.75 & $-30.6$~dB & $2.2^{\circ}$ & $0.8\%$ & $0.9998$ & $-28.4$~dB \\
true-3D $M{=}8$, two classes & 4.50 & $-29.4$~dB & $2.4^{\circ}$ & $1.4\%$ & $0.9996$ & $-27.4$~dB \\
\bottomrule
\end{tabular}
\caption{Agreement of the receiver signals with the $16$-$\ppw$ reference,
for the worst of the three receivers. The difference is the largest
sample difference normalized by the peak of the reference. The phase is
the time shift that best aligns the two signals, at $f_0$. The amplitude
is the difference of the peak amplitudes, and the correlation is
computed after alignment.}
\label{tab:composed-acc}
\end{table}

The modelled and measured speed-ups
differ by a factor of about two. The absorbing layer explains most of the
difference. Its depth is fixed
in cells, so its share of the computed grid grows from $43\%$ at the
baseline to $63\%$ at the coarsest configuration, and the $\ppw^{4}$
law does not include that computation. The remainder is due to GPU launch
and occupancy efficiency, which the model assumes to be constant and which is lower at
these small grid sizes.

\subsection{Convergence at the operating sampling}
\label{sec:xval}

\begin{figure}[t!]
\centering
\includegraphics[width=\textwidth]{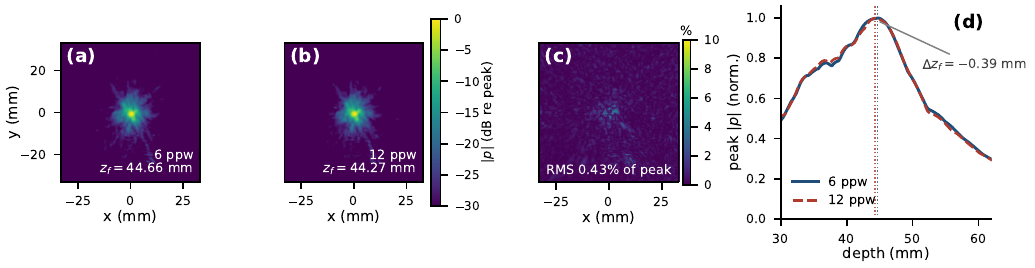}
\caption{\textbf{(a, b)} Peak-normalized focal-plane amplitude of the
transcranial benchmark of \S\ref{sec:xval} at $6$ and $12~\ppw$, on a shared dB
scale, with the focal depth $z_f$ of each. \textbf{(c)} Magnitude of the
difference between the two planes. \textbf{(d)} Axial profiles at the two
resolutions.}
\label{fig:asm-xval}
\end{figure}

We test the convergence of the solver at the operating sampling on the
transcranial benchmark of the
angular-spectrum solver of Ref.~\cite{asmhet}, in which a two-cycle
\SI{1}{MHz} burst from a sparse $1024$-element array is focused at
\SI{50}{mm} through a slab of skull CT. We ran the same geometry at the
operating $6~\ppw$ and at $12~\ppw$. Figure~\ref{fig:asm-xval} shows
the focal plane at the two resolutions (a, b), their
difference (c) and the axial profiles (d).
Refining the grid moves the focal depth by \SI{0.39}{mm}, less than half
a wavelength, and changes the focal plane by $0.43\%$ of peak in RMS, so
the solution is converged at the operating point.

\subsection{Transcranial demonstrations}
\label{sec:hero}

\begin{figure}[t!]
\centering
\includegraphics[width=\textwidth]{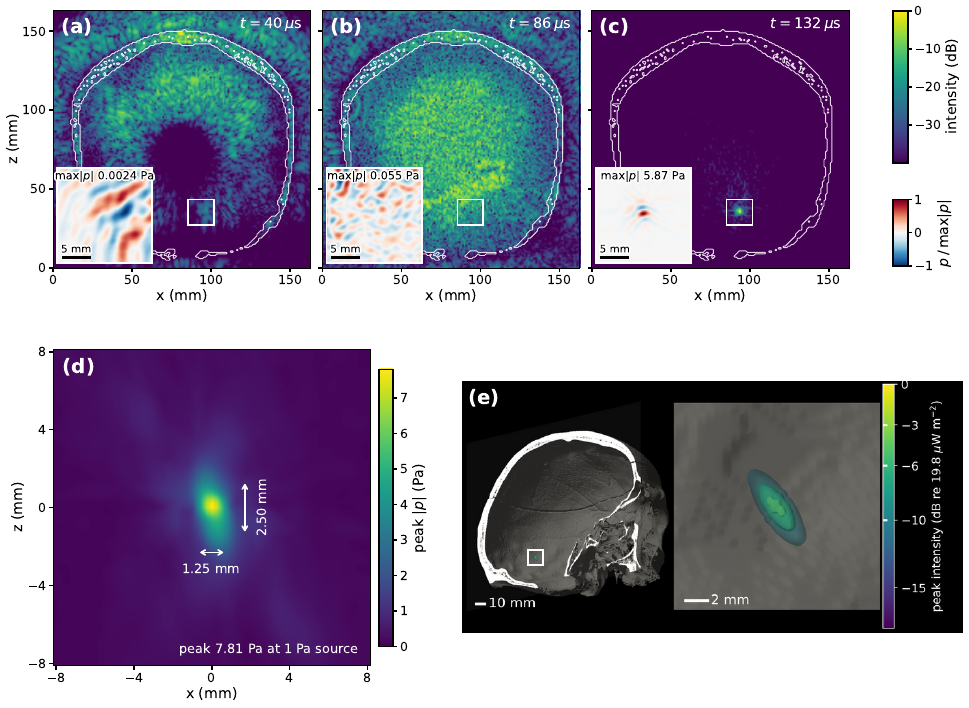}
\caption{Time-reversal focusing through a human skull
on a $748\times910\times746$ grid at $6.16~\ppw$. \textbf{(a--c)}
Intensity in the
coronal plane of the target at $40$, $86$ and \SI{132}{\micro s}, each
over $40$~dB relative to its own maximum, with the skull contour in
white. The insets show the signed pressure in the \SI{16.25}{mm} focal
box (white square), normalized to the maximum printed on each.
\textbf{(d)} Peak pressure amplitude in the coronal plane of the focal
box, with the full widths at half maximum. \textbf{(e)} Volume rendering
of the peak intensity with the $-3$, $-6$ and $-10$~dB isosurfaces,
relative to the focal peak of \SI{19.8}{\micro W.m^{-2}} for a \SI{1}{Pa}
source. The white box in the view of the whole skull marks the focal
spot, which is enlarged on the right. The simulation has $508$ million cells and $5802$ steps
(\SI{188}{\micro s}) and ran in $8.8$ minutes on one GPU with
\SI{37.6}{GB} of device memory.}
\label{fig:hero3d}
\end{figure}

We present two three-dimensional demonstrations at application scale, a
single simulation of a large volume and an imaging sequence of many
simulations. Figure~\ref{fig:hero3d} shows the first demonstration, a
time-reversal focus through a human skull. The head model is derived
from CT~\cite{tuba} and discretized at $6.16$ ppw and \SI{1}{MHz}, with soft tissue
at \SI{1540}{m/s} and bone at \SI{2900}{m/s}. A point emitter at the left
dentate nucleus produced the field that was recorded on the outer skull
surface, and a $195{,}874$-element surface source re-emits that field
time-reversed. The solver advanced the $748\times910\times746$ grid
($508$ million cells, \SI{37.6}{GB} on one GPU) through $5802$
steps in $8.8$ minutes including setup. During time stepping it advances
$5.8$ billion cells per second, and a step takes $1.6\%$ longer than in the same run without SPLAT,
less than the $3.4\%$ measured on the smaller grid of Table~\ref{tab:splat-cost}.
Panels (a--c) show the intensity in the coronal
plane of the target as the wave converges, panel (d) shows the peak
pressure in the focal plane, and panel (e) shows a volume rendering of
the peak intensity. The focal peak is \SI{7.81}{Pa} for a \SI{1}{Pa}
source, with full widths at half maximum of $1.25\times2.75\times2.5$~mm.

\begin{figure}[t!]
\centering
\includegraphics[width=\textwidth]{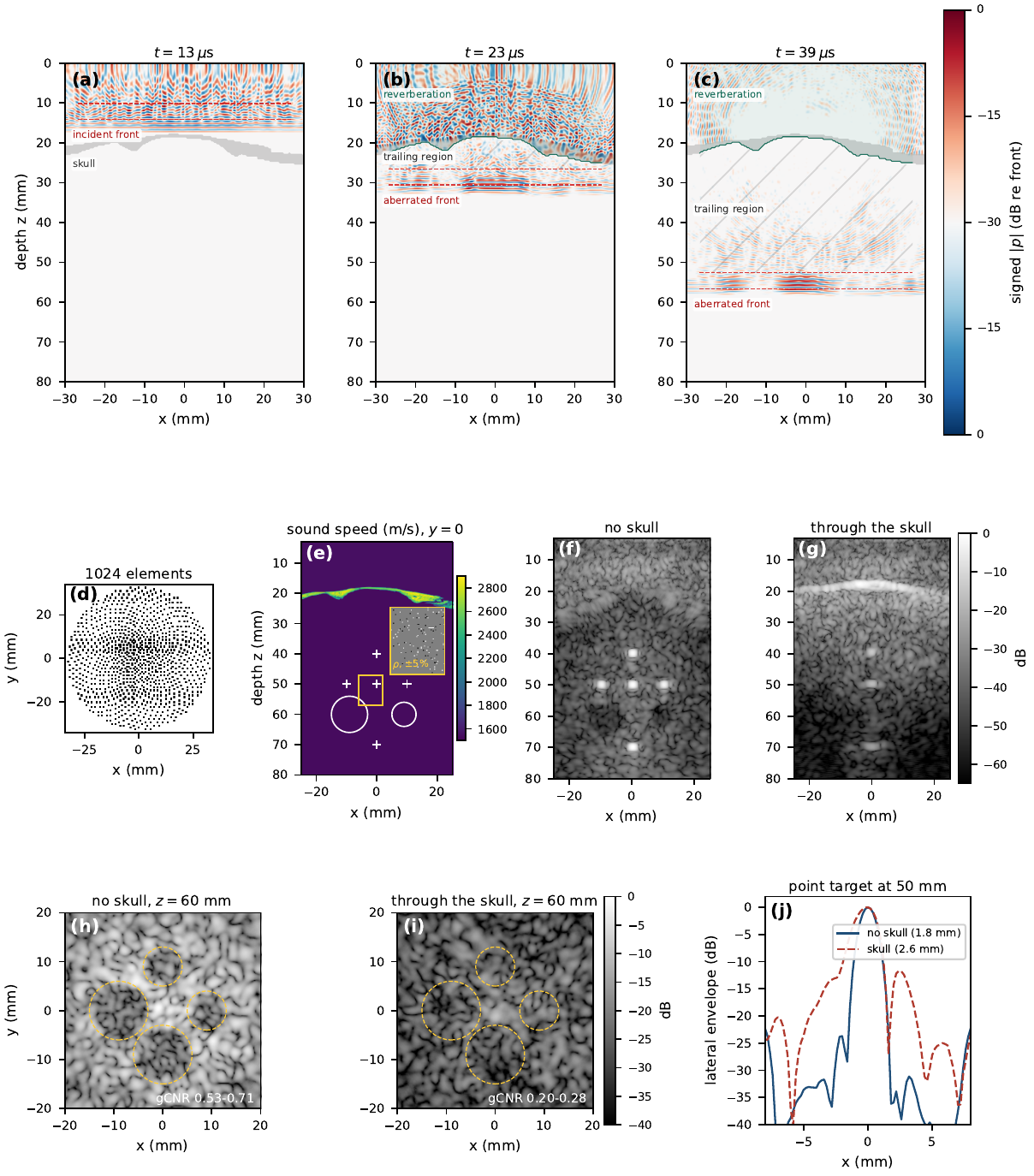}
\caption{Transcranial three-dimensional B-mode with a $1.5$~MHz sparse
array of $1024$ elements and $25$ plane waves. \textbf{(a--c)} Signed
pressure of the $0^{\circ}$ transmit in the $y=0$ plane at $13$, $23$ and
\SI{39}{\micro s}, on a signed logarithmic scale over $30$~dB relative to
the front, with the skull in gray. The dashed red lines mark the $-6$~dB
extent of the front of the same transmit without the skull, green marks
the scalp and the bone above the inner table, and the hatched region lies
behind the front. \textbf{(d)} Element positions of the sparse array.
\textbf{(e)} Sound speed in the $y=0$ plane with the point targets ($+$)
and the lesions (circles). The inset shows the density in the boxed
region. \textbf{(f, g)} Compound B-mode in the same plane without and
through the skull, over $65$~dB relative to the maximum without the skull
below \SI{32}{mm}, with a depth gain that matches the two-way absorption
of the brain. \textbf{(h, i)} C-planes at the lesion depth with the
lesion outlines dashed. \textbf{(j)} Lateral envelope through the point
target at \SI{50}{mm}. Each transmit has $192$ million cells and $5614$
steps and took \SI{194}{s} and \SI{11.2}{GB} on one GPU.}
\label{fig:hero2d}
\end{figure}

Figure~\ref{fig:hero2d} shows the second demonstration, three-dimensional
transcranial B-mode imaging through the temporal window at $1.5$~MHz. The
micro-CT of a human skull~\cite{tuba,kirchner2022} is placed under a $1024$-element sparse matrix
array (panels d, e), on a $171$ \textmu m grid ($6$ ppw, $192$ million
cells and $1031$ materials), with a $25$-plane-wave sequence. The brain
contains sub-resolution density scatterers, seven point targets and four
anechoic lesions. We ran the sequence through the skull and with the bone
replaced by brain, with the same scatterers. Each transmit took \SI{194}{s} and \SI{11.2}{GB} on one GPU, and
the $50$ simulations took $2.7$ GPU hours. The images are formed by
delay-and-sum at \SI{1540}{m/s} with no aberration correction (panels
f--i). Without the skull the point targets have a lateral width of
$1.8$~mm and the lesions reach a generalized contrast-to-noise ratio
(gCNR) of $0.53$ to $0.71$. Through the skull the point targets lose
$12$ to $41$~dB, the axial target at \SI{50}{mm} broadens to $2.6$~mm
with sidelobes near $-12$~dB instead of $-24$~dB (panel j), and the
lesion gCNR falls to $0.20$ to $0.28$.

Figure~\ref{fig:hero2d}(a--c) shows the pressure of the $0^{\circ}$
transmit as it crosses the squama, with the degradation regions of
Ref.~\cite{soulioti2026} marked. Relative to the field within
\SI{6}{mm} of the nominal front, the front loses $3$ to $4$~dB to
aberration, and the reverberation above the inner table is $7$ to $9$~dB
higher than without the skull. In the region behind the front the skull
adds no co-directional energy, and the point
targets of panels (f, g) have no axial tail. In this medium the skull
therefore degrades the image through aberration and reverberation and
not through trailing clutter.

\subsection{Particle velocity and radiation force}
\label{sec:velocity}

The solver can also output the particle velocity
with the pressure. Each
component is averaged from the staggered half-grid onto the pressure
cell, and the pressure written with it is averaged over the two time
levels, so pressure and velocity are co-located in space and time.
Without that correction, the half step between them would scale the
time-averaged product $\langle p\,\bm{v}\rangle$ by $\cos(\omega\dt/2)$,
an error of $1.2\%$ at $6~\ppw$ and $4.9\%$ at a $3~\ppw$ band top. With both
corrections the intensity is available as the Poynting vector
$\bm{I}=\langle p\,\bm{v}\rangle$ instead of the plane-wave estimate
$\langle p^{2}\rangle/(\rho c)$, which fails near a converging focus, and the radiation force that drives a
shear wave, $\bm{f}=2\alpha\bm{I}/c$, follows as a vector. Through $\rho\,\partial_t v_a=-\partial_a p$, each output component
correlates at $0.96$ with the pressure gradient along its own axis and
at $0.03$ or less with the other two. On axis, the phase between $p$ and
$v$ agrees with the spherical-wave value $\arctan(1/kr)$ to
$0.08^{\circ}$.

\FloatBarrier
\section{Discussion}
\label{sec:discussion}

The main result of this work is that the terms of a finite-difference
scheme can be calibrated together at the level of the stencil, against
the discrete dispersion relation of the scheme at the sampling at which
it runs, and that the resulting gains compound. At low $\ppw$ the
accuracy was limited by the terms that accompany the difference
operator, and each of those terms can be recalibrated against the
discrete symbol of the stencil operator. The recalibrated stencil lowers
the number of operations per wavelength, and the attenuation operator and
the absorbing layer lower the memory per cell without raising the
sampling again. The symbol
reproduces the leapfrog eigenphase on plane waves to $3\times10^{-15}$
(Appendix~\ref{sec:symbol}), it predicts the dimensional bias measured
on the GPU to within one percent of the effect
(Table~\ref{tab:st-dimbias}), and it is used to evaluate each candidate
stencil without a simulation (Fig.~\ref{fig:st-payoff}).
A wider axis stencil does not lower the required $\ppw$, whereas a
second diagonal class does. At the two new operating points the
receiver signals differ from the $16$-$\ppw$ reference by
$-30.6$ and $-29.4$~dB of the peak, compared with $-30.7$~dB for the
baseline (Table~\ref{tab:composed-acc}). The calibration method applies
to any configuration, but a coefficient set depends on the grid, band,
dimension and Courant number for which it was fitted, and the optimized
boundary profiles depend on the $\ppw$ and the layer depth.

The gain in computational efficiency is large because the cost of a
simulation grows as a high power of the sampling. The number of
operations scales as the third power of the $\ppw$ in two dimensions and
as the fourth power in three. Sampling at $5.75~\ppw$ instead of $8$
therefore requires $2.7$ times fewer operations in two dimensions and
$3.75$ times fewer in three, and sampling at $4.50~\ppw$ requires $10$
times fewer in three dimensions. Two classes of simulation become
accessible as a result. The first class consists of large simulations
that were limited by memory or by duration. The transcranial volume of
\S\ref{sec:hero} has $508$ million cells and uses \SI{37.6}{GB}, which
is $80$ bytes per cell. Two relaxation mechanisms would add twelve
full-grid fields in single precision, $48$ bytes per cell and about
\SI{23}{GB}, and the volume would not fit on the device. The solver
advances that volume at $5.8$ billion cells per second, because a stencil
update is local and all cells are advanced concurrently, which a method
based on a global transform cannot do without moving data across the
whole domain. A simulation of this size can thus run on one workstation
GPU or one cloud instance, without a cluster. The second class consists
of smaller simulations that are repeated many times, such as parameter
studies, imaging sequences and the generation of training data, where the
duration of one run determines how quickly a study can be iterated. The
measured speed-up of the whole simulation is $2.33\times$ and
$3.90\times$ on a small benchmark in which the boundary layer occupies
$43$ to $63\%$ of the cells (Table~\ref{tab:st-net}) and setup takes
$30$ to $45\%$ of the run. Both shares are smaller in a large volume, so
the whole-simulation speed-up underestimates the gain per step.

The same properties reduce the cost of the gradient, which makes
gradient-based methods a third class of accessible problems. The reverse
pass stores only the pressure and the particle velocity, and a
three-dimensional gradient takes $4.4$ to $4.9$ times as long as a
forward simulation. Inversion, calibration against measurement and
learning can therefore use the same nonlinear, heterogeneous and
attenuating discrete physics as the forward simulation, at the same
coarse sampling.

The relaxation formulation of Fullwave~2.5~\cite{fullwave25}, our
laboratory's own solver, remains better in bandwidth, exponent range and
physical completeness (Table~\ref{tab:splat-relax}). It fits $4.3$
octaves where the operator here fits one, and it includes the causal
dispersion that the operator here omits, about $0.06\%$ over the octave in
soft tissue and $2\%$ in cortical bone. Applications in which the causal
phase velocity is important across the band therefore require the
relaxation formulation and its auxiliary state. The advantages of the
state-free operator are in memory and computational cost, and its
calibration against the discrete symbol allows it to be used at a band
top of $3\,\ppw$, where a continuum fit has an error of $17\%$.
The $\{1,\Lambda\}$ fit is stable
only up to a maximum exponent, which at this band top is near $y{=}1.70$
(Fig.~\ref{fig:splat-stab}) and is the effective exponent of the discrete
Laplacian itself. The four-coefficient fit extends the range to the
thermoviscous case $y{=}2$, with an error of $2.0\%$ in 2D and $4.3\%$ in
3D over band and angle (\S\ref{sec:splat-cost}).

The optimized boundary layer also has limitations. In three dimensions
the stretch does not improve the layer, so it is fixed at
$\kappa\equiv1$ and only the taper is optimized
(Table~\ref{tab:bd-ladder3d}). At heterogeneous edges the
layer keeps its advantage for smooth random media but not for strong
contrasts. Energy guided along an impedance contrast arrives at grazing
incidence. In a layered medium with sound speeds of $1450$ and
\SI{1600}{m/s} the sponge, the C-PML and the optimized layer then give
$-29.8$, $-29.3$ and $-30.0$~dB at a footprint of $21$ cells. Inside the layer the Laplacian of the
attenuation operator is evaluated on unstretched coordinates. The effect
of this approximation on the truncation loss in two dimensions is
$0.06$~dB at $\alpha_0=0.5$ and $0.14$~dB at
$\alpha_0=\SI{3}{dB.MHz^{-1}.cm^{-1}}$, and it was not measured in three. Finally, these truncation losses
cannot be compared with
the reflection coefficients published for Fullwave~2 and
2.5~\cite{fullwave2,fullwave25}, which measure one plane-wave reflection
from a single face at $16\,\ppw$, while the truncation losses here include
grazing, corner and repeated reflections from a point source at
$6\,\ppw$.\ %

The combined benchmark has a limited scope. It covers one problem, it is
linear, graded heterogeneity was not tested, and its accuracy columns
measure self-convergence relative to the same solver on a finer grid
(\S\ref{sec:composed}). Fullwave was compared with k-Wave and with
other solvers in the transcranial intercomparison
benchmark~\cite{aubrybench2022}, and its numerical performance was
compared with that of k-Wave in the description of
Fullwave~2.5~\cite{fullwave25}, so those comparisons are not repeated
here.
The benchmark compares operating points and
measures the combination of the changes, and the contribution of each
change alone is reported in
\S\S\ref{sec:stencils}--\ref{sec:boundaries}. Three differences between
the configurations were not controlled. First, the attenuation of the
baseline is frequency-flat and gives \SI{1.5}{dB.cm^{-1}} where the
stated medium requires $0.5\times3^{1.1}=\SI{1.674}{dB.cm^{-1}}$, so its
$-30.7$~dB includes a $10.4\%$ error in the medium model in addition to
the resolution error.
Second, the attenuation coefficients of the two-class configuration were
fitted against the three-dimensional dispersion relation of the
single-class stencil and not against that of the two-class stencil it
runs with.
Third, the baseline uses the sponge, and its reflection is part of the
baseline difference. With the optimized layer the baseline differs from
the reference by $-34.9$~dB for the two-period burst and by $-33.0$~dB
for the eight-period burst.

The verification of the gradients has its own limits. The differentiable
twin and the solver were written by the same author, so the comparison
tests verify that the two implementations are consistent and are not an
independent replication. One released differentiable solver verifies its
gradients in double precision to second order~\cite{deepwave}, which is a
more complete verification than ours. The GPU adjoint does not support
the biharmonic coefficient $a_4$ or the second rhombus class. In
addition, the Fullwave solver evaluates the nonlinear factor of
Eq.~(\ref{eq:updp}) at the half step $n+\frac12$, where the divergence
that it multiplies is defined, whereas the manually derived adjoints, in
2D and on the GPU, differentiate the factor at step $n$. The two forms
agree at linear amplitude. At finite amplitude the GPU gradient is
therefore that of a slightly different discretization of the nonlinear
term, while the differentiable twin implements the half-step form and
its gradients are those of the scheme of the solver.

\section{Conclusion}
\label{sec:conclusion}

The stencil coefficients, the attenuation and the absorbing layer of a
finite-difference full-wave solver were recalibrated together against the
discrete symbol of the stencil operator at the operating sampling, and
the gains in operations per wavelength and in memory per cell compound.
Stencil coefficients solved for the
dimension they are used in remove a material-dependent bulk-speed bias of
up to $+1.65\%$, and coefficients solved for the operating band lower the
required sampling from $8$ to $5.75~\ppw$ at unchanged support, which
is $2.7$ times fewer cells and $3.75$ times fewer operations in three
dimensions. A second diagonal stencil class lowers the sampling to
$4.50~\ppw$, which is $5.6$ times fewer cells and $10$ times fewer
operations. A
state-free attenuation operator with four coefficients per material
replaced the relaxation mechanisms and their six full-grid auxiliary
fields per mechanism in 3D at a
measured cost of $0.9\%$ per step in 2D and $3.4\%$ in 3D. The absorbing
layer was rebuilt as an optimized amplitude taper and a real stretch with
no auxiliary field, and it improves on the sponge of the same footprint
by $36.9$~dB in 2D and by $30.7$~dB in 3D. In a three-dimensional
benchmark the recalibrated stencil, the attenuation operator and the
optimized layer together run $2.33$ and $3.90$ times faster than the
$8$-$\ppw$ baseline, in $0.86$ and \SI{0.51}{s} instead of
\SI{1.99}{s} for the whole run. Their receiver signals reproduce a $16$-$\ppw$ reference to
within $2.4^{\circ}$ of phase and $1.4\%$ of peak amplitude, compared with
$1.3^{\circ}$ and $0.5\%$ for the baseline. A transcranial volume of
$508$ million cells runs on one graphics processor in \SI{37.6}{GB} and
$8.8$ minutes, at $5.8$ billion cells per second. Two relaxation
mechanisms would add about \SI{23}{GB}, and the volume would not fit on
the \SI{48}{GB} device.
Large simulations that were limited by memory or by duration thus fit on
one workstation GPU or one cloud instance, and smaller simulations that
are repeated many times can be iterated $2.3$ to $3.9$ times faster.

The absorbing layer was optimized with a differentiable twin that agrees
with the Fullwave solver to within $10^{-6}$ in two and three dimensions
and whose gradients are verified against independently derived adjoints.
The differentiable twin also gives the gradients of the receiver signals
with respect to sound speed, density, nonlinearity, attenuation and the
source waveform. A gradient takes $2.3$ times as long as the forward pass of the
differentiable twin, and the GPU adjoint, which includes the state-free
attenuation operator and the optimized absorbing layer, computes a
three-dimensional gradient in $4.4$ to $4.9$ times the duration of a forward simulation.
Full-waveform inversion, calibration against measurement and
physics-informed learning can therefore use the same discrete physics, at
the same coarse sampling, as the forward simulations.
The limits of these results are stated in \S\ref{sec:discussion}. In
particular, the combined benchmark is linear and does not include graded
heterogeneity.

\section*{Code availability}
The solver is available at
\texttt{github.com/pinton-lab/fullwave2-ultra}.

\FloatBarrier

\clearpage
\appendix
\renewcommand{\thefigure}{\thesection\arabic{figure}}
\renewcommand{\thetable}{\thesection\arabic{table}}
\renewcommand{\theHfigure}{\thesection\arabic{figure}}
\renewcommand{\theHtable}{\thesection\arabic{table}}

\section{The discrete symbol}
\label{sec:symbol}

Equations~(\ref{eq:symbol}) and~(\ref{eq:Sj}) of \S\ref{sec:stencils}
follow from a plane wave $p\propto\exp[i(\bm{k}\!\cdot\!\bm{x}-\omega t)]$
with $\bm{k}=k\bm{n}$ in the linear, lossless, identity-stretch form of
Eqs.~(\ref{eq:updu})--(\ref{eq:updp}). The half-grid phase factors
cancel between the half-steps and leave $\bar S$ real. The calibrations
here are fitted against this symbol, and on lattice-exact plane waves
the leapfrog eigenphase reproduces it to $3\times10^{-15}$ relative in
two and three dimensions, in arbitrary directions and down to
$\ppw=1.5$. A real stretch preserves this structure. Each round trip
divides the $j$-derivative by $\kappa_{j1}\kappa_{j2}$, so for a stretch
that varies slowly on the scale of the stencil
\begin{equation}
S_j \;\longrightarrow\; \frac{S_j}{\sqrt{\kappa_{j1}\kappa_{j2}}} ,
\label{eq:Sstretch}
\end{equation}
whose $k\dx\to0$ limit is exactly the published relation
(Ref.~\cite{fullwave2}, Eq.~(33), and Ref.~\cite{fullwave25}, Eq.~(9)) at
$\gamma_1=\gamma_2=0$. The stretch rescales the symbol of the stencil
per axis and per depth.

As $k\dx\to0$, Eq.~(\ref{eq:Sj}) gives
$S_j\to k\dx\,n_j[\sum_m a_m(m+\tfrac12)+(d{-}1)d_{22}]$, with the rhombus
contributing once per transverse direction, and this is
Eq.~(\ref{eq:slope}) of \S\ref{sec:st-bias}. The wider second class
$\{(2,2)\}$ of \S\ref{sec:st-rhombus} enters as $+6\,d_{32}$ in three
dimensions. A $d{=}2$ coefficient set used in a $d{=}3$
solver, which applies the rhombus in two transverse planes, gives
$c_{\mathrm{num}}/c\to1+2d_{22}(r)$, which is the bulk sound-speed bias
of Table~\ref{tab:st-dimbias}. The bias is not a low-$\ppw$ effect. On
axis at $r=0.2$ the Tan--Huang coefficients give
$c_{\mathrm{num}}/c-1=+3.704$, $+4.153$, $+4.180$ and
$+4.1484\times10^{-3}$ at $\ppw=4$, $8$, $16$ and $512$, compared with an
exact $k\to0$ limit of $+4.14830\times10^{-3}$, so grid refinement does
not remove it.

\FloatBarrier
\section{Notation}
\label{sec:notation}
\setcounter{figure}{0}\setcounter{table}{0}

Table~\ref{tab:notation} lists the notation of the paper. Fullwave~2 and
2.5 use $\kappa$ for the medium compressibility and for the stretch
scalings. Here $\kappa$ always has axis and operator subscripts and
denotes the stretch, and the compressibility is written $1/K$. $M$ is the
one-sided half-width of the stencil, and
Refs.~\cite{fullwave2,fullwave25} write the same eight-tap
operator as $M{=}4$ because they count antisymmetric pairs. The earlier
formulation and the reduction used here are settings of the
stretched-operator family of Eq.~(\ref{eq:stretchdef}). In
this work $N{=}0$ in the interior and in the layer, so
$\psi^{\nu}_{js}\equiv0$ and no auxiliary field is advanced. The stretch
$\kappa_{js}$ is real, equal to one in the interior, and departs from one
only as an optimized profile in the layer. The attenuation and the
boundary damping are applied outside the derivative by $\mathcal{A}$
(Eqs.~\ref{eq:aexp},~\ref{eq:splat} and~\ref{eq:sponge}).

\begin{table}[htbp]
\centering
\footnotesize
\setlength{\tabcolsep}{4pt}
\begin{tabular}{@{}lll@{}}
\toprule
Symbol & Meaning & Where it is set \\
\midrule
$p,\ \bm{v}$ & pressure, particle velocity & state, Eqs.~(\ref{eq:momentum})--(\ref{eq:state})\\
$c,\ \rho,\ K{=}\rho c^2$ & sound speed, density, bulk modulus & per-cell medium maps\\
$\beta = 1+B/2A$ & nonlinearity coefficient & per-cell map (Eq.~\ref{eq:state})\\
$\alpha_0,\ y$ & power-law absorption pair & per-material (Eq.~\ref{eq:powerlaw})\\
$\dx,\ \dt$ & grid spacing, time step & run configuration\\
$r = c\dt/\dx$ & local Courant ratio & per cell, via $c$ (\S\ref{sec:discrete})\\
$\ppw = \lambda/\dx$ & points per wavelength & run configuration\\
$M$ & one-sided axis half-width of the stencil & fixed for a simulation ($6$ or $8$)\\
$a_m,\ d_{22}$ & axis and rhombus stencil coefficients & per Courant zone\\
$\nabla_1,\ \nabla_2$ & stretched gradient, stretched divergence & Eqs.~(\ref{eq:momentum})--(\ref{eq:state}), (\ref{eq:stretchdef})\\
$\kappa_{js}$ & real stretch scaling, axis $j$, operator $s$ & identity, or optimized (Eq.~\ref{eq:stretch})\\
$\psi^\nu_{js},\ N$ & relaxation memory fields, their number & Eq.~(\ref{eq:psi}), $N{=}0$ here\\
$d^\nu_{js},\ \alpha^\nu_{js}$ & scaling-dependent, -independent damping & Eq.~(\ref{eq:stretchdef}), not used here\\
$\mathcal{A}$ & per-cell per-step amplitude multiplier & absorption $+$ boundary (Eqs.~\ref{eq:aexp},~\ref{eq:sponge})\\
$\bar S,\ S_j$ & discrete spatial symbol & Eq.~(\ref{eq:Sj})\\
$\Lambda,\ \Lambda_d$ & compact and diagonal Laplacian symbols & Eqs.~(\ref{eq:gain}),~(\ref{eq:lapd})\\
\bottomrule
\end{tabular}
\caption{Notation. The last column gives where each quantity is set.}
\label{tab:notation}
\end{table}

\FloatBarrier
\section{Supplementary stencil analyses}
\label{sec:st-supp}
\setcounter{figure}{0}\setcounter{table}{0}

\begin{figure}[t!]
\centering
\includegraphics[width=\textwidth]{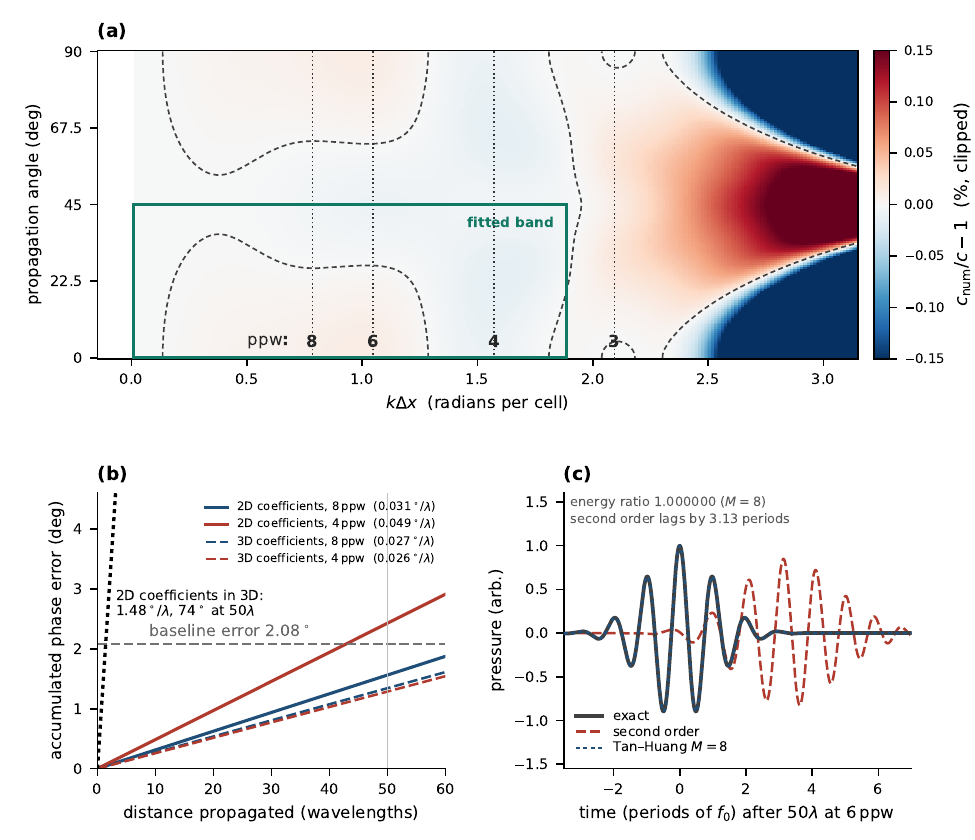}
\caption{\textbf{(a)} Phase-speed error of the Tan--Huang $M{=}8$ stencil over
wavenumber and angle at $r{=}0.2$ in two dimensions. The band over which
the coefficients were solved ($k\dx\in[0.01,0.6\pi]$,
$0^{\circ}$--$45^{\circ}$) and the operating grids are marked, and the
dashed curve is the zero-error contour. \textbf{(b)} Accumulated phase
error as a function of distance, with each coefficient set evaluated in
its own dimension. The dotted line is the dimensional bias of
\S\ref{sec:st-bias}. \textbf{(c)} A three-cycle pulse propagated over
$50\lambda$ at $6~\ppw$ and $45^{\circ}$, with each spectral component
advanced at its numerical phase velocity.}
\label{fig:st-process}
\end{figure}

This appendix gives the details of the dispersion metric
(Fig.~\ref{fig:st-process}), the narrow-support alternative $M{=}6$, and
the limit on the number of diagonal classes.

Figure~\ref{fig:st-process}(a) shows that accuracy is gained inside the
design band at the expense of accuracy outside it, so the choice of
coefficients determines where the error crosses zero. In
Fig.~\ref{fig:st-process}(b) the phase error grows linearly with
distance, so the ranking of the stencils does not change with distance.
The two dimensions are comparable, with
$0.027$ and $0.031^{\circ}$ per wavelength at $8~\ppw$, whereas a $d{=}2$
coefficient set used in a three-dimensional solver accumulates
$1.48^{\circ}$ per wavelength and $74^{\circ}$ over fifty wavelengths.
Figure~\ref{fig:st-process}(c) shows the consequence for a pulse. The
classical second-order operator on the same grid slips by $3.13$ periods,
while the Tan--Huang stencil is indistinguishable from the exact result.

The broad-band $M{=}6$ stencil has two fewer taps per axis. At $6~\ppw$
and $r{=}0.2$ its phase error $\Delta\phi$ of Eq.~(\ref{eq:st-phi}) is
$+0.85^{\circ}$, $+0.37^{\circ}$, $-0.54^{\circ}$ and $-0.98^{\circ}$ at
$0^{\circ}$, $15^{\circ}$, $30^{\circ}$ and $45^{\circ}$, compared with
$+2.00^{\circ}$, $+1.28^{\circ}$, $-0.33^{\circ}$ and $-1.33^{\circ}$ for
the Tan--Huang $M{=}8$ stencil. Its worst-case error is therefore
smaller, although its error is not smaller at all angles. In 3D a step
takes $2.96$~ms for $M{=}6$ and $3.39$~ms for $M{=}8$, a factor of
$0.873$, because the kernels are limited by memory bandwidth and two
fewer taps per axis remove only $12$ of the $73$ pressure reads per cell.
The 3D heterogeneous case with aberration has not been tested, so we do
not recommend $M{=}6$ for strongly aberrating media.

The number of diagonal classes is limited by the resources that the
difference kernels use on the GPU. On this architecture the kernels with
four classes run at a lower occupancy for all the block shapes tested,
so four classes were not implemented. These results were measured on one GPU and one
test case, so the choice of support has to be evaluated again for each
architecture.

\FloatBarrier
\section{Supplementary attenuation analyses}
\label{sec:splat-supp}
\setcounter{figure}{0}\setcounter{table}{0}

This appendix gives the details of the calibration of \S\ref{sec:splat}.
The frequency-flat multiplier of Eq.~(\ref{eq:aexp}) has a relative error
of $(f_{\mathrm{ref}}/f)^{y}-1$, where $f_{\mathrm{ref}}$ is the frequency at which it is exact, with respect to the power law of
Eq.~(\ref{eq:powerlaw}), which is independent of $\alpha_0$, the grid and
the scheme. With the reference at $f_0$, the error at $2f_0$ is
$-29.3\%$, $-50.0\%$, $-53.3\%$ and $-75.0\%$ for $y=0.5$, $1.0$, $1.1$
and $2.0$. Most of the accuracy of the calibration comes from the use of
the discrete symbol. A fit against the continuum symbol $-(k\dx)^2$,
applied with the discrete operator, has a worst in-band error of $17.3\%$
in 2D and $15.5\%$ in 3D at the operating point, whereas the fit against
the discrete $\Lambda$ has $1.72\%$ and $2.22\%$.

\begin{table}[htbp]
\centering

\begin{tabular}{lcccc}
\toprule
\multicolumn{5}{l}{\emph{Bandwidth}, band top fixed at $3\,\ppw$, $y=1.0$, 2D} \\
octaves & 0.5 & 1 & 1.5 & 2 \\
worst in-band error (\%) & 0.1 & 2.1 & 6.6 & 13.3 \\
\bottomrule
\end{tabular}

\vspace{0.7em}
\begin{tabular}{lccccccc}
\toprule
\multicolumn{8}{l}{\emph{Resolution}, one octave, $y=1.1$, $r=0.30$, $M=8$} \\
$\ppw$ at $f_0$ & 4 & 5 & 6 & 8 & 12 & 16 & 24 \\
\midrule
worst error, 2D (\%) & 5.10 & 1.25 & 1.72 & 3.56 & 4.75 & 5.16 & 5.44 \\
worst error, 3D (\%) & 1.32 & 0.72 & 2.22 & 3.81 & 4.86 & 5.22 & 5.47 \\
\bottomrule
\end{tabular}

\vspace{0.7em}
\begin{tabular}{lccc}
\toprule
\multicolumn{4}{l}{\emph{Discrete and continuum symbol}, $\Lambda/[-(k\dx)^2]$} \\
$\ppw$ & 3 & 6 & 16 \\
\midrule
on axis           & 0.684 & 0.912 & 0.987 \\
design direction  & 0.757 & 0.934 & 0.990 \\
\bottomrule
\end{tabular}
\caption{Range of validity of the $\{1,\Lambda\}$ fit. Top, worst in-band
$|\alpha|$ error as a function of the calibration bandwidth, with the
band top at $3\,\ppw$. Middle, the same error as a function of
resolution for one octave. Bottom, the discrete symbol of the compact
Laplacian as a fraction of the continuum $-(k\dx)^2$.}
\label{tab:splat-scope}
\end{table}

Table~\ref{tab:splat-scope} gives the range of validity of the
$\{1,\Lambda\}$ fit. The error increases with the calibration bandwidth
and exceeds $5\%$ above one octave, so the calibration is limited to one
octave. The error is not monotone in resolution, and its minimum is just
below the calibrated window. The discrete symbol differs
from the continuum symbol by $32\%$ on axis and $24\%$ along the design
direction at $3\,\ppw$, and by about $1\%$ at $16\,\ppw$.

\subsection{Isotropy and the stability envelope}
\label{sec:splat-iso}

Because $\Lambda$ is anisotropic, an absorber calibrated along
one direction attenuates the other directions incorrectly. In 2D the
compact basis has an error of $1.72\%$ along its design direction and
$7.44\%$ at $45^{\circ}$ (Table~\ref{tab:splat-iso}). The second
operator $L_d$ of Eq.~(\ref{eq:splat}) corrects this, with
$(\tilde{\mathcal{A}}, a_2, a_2^d)$ fitted by least squares over
directions and band at the discrete symbols. The worst error over band
and angle is then $0.84\%$ in 2D and $1.14\%$ in 3D.

\begin{table}[htbp]
\centering

\begin{tabular}{lcccc}
\toprule
& \multicolumn{2}{c}{design direction} & \multicolumn{2}{c}{band $\times$ angle} \\
\cmidrule(lr){2-3}\cmidrule(lr){4-5}
basis & 2D & 3D & 2D & 3D \\
\midrule
$\{1,\Lambda\}$            & 1.72 & 2.22 & 7.44 & 9.90 \\
$\{1,\Lambda,\Lambda_d\}$  & ---  & ---  & 0.84 & 1.14 \\
\bottomrule
\end{tabular}
\caption{Worst $|\alpha|$ error (\%) of the compact and isotropized bases along
the design direction and over band and angle. $L_d$ consists of
four corner taps in 2D and twelve edge taps in 3D.}
\label{tab:splat-iso}
\end{table}

\begin{figure}[htbp]
\centering
\includegraphics[width=0.92\textwidth]{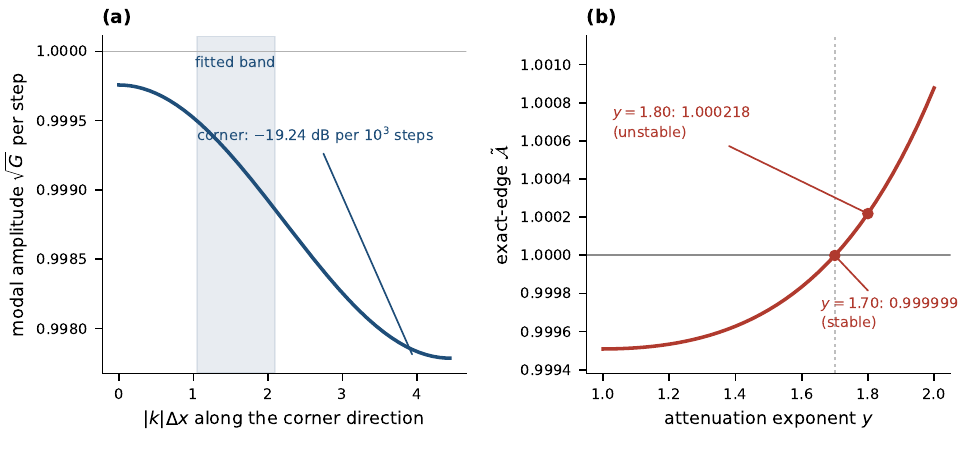}
\caption{\textbf{(a)} Modal amplitude $\sqrt{G}$ of the $\{1,\Lambda\}$ fit as a
function of wavenumber along the corner direction. \textbf{(b)} The
exact-edge $\tilde{\mathcal{A}}$ as a function of the exponent $y$,
which crosses unity just above $y=1.70$.}
\label{fig:splat-stab}
\end{figure}

$G$ is a polynomial in $\Lambda$, and $\Lambda$ is monotone
non-increasing in $|\bm{k}|$ along every direction and reaches $-4d$ at
the zone corner, so a bound on $G$ over $[-4d,0]$ holds everywhere. The
$\{1,\Lambda\}$ basis with $\tilde{\mathcal{A}}\le1$ and $a_2\ge0$ is
monotone and does not exceed unity (Fig.~\ref{fig:splat-stab}a).
In the $\{1,\Lambda,\Lambda^2\}$ basis, $a_4>0$ for $y<2$ increases the
gain above the band. The peak gain is $1.0081$, $1.0294$ and $1.0662$ at
band tops of $6$, $8$ and $10\,\ppw$, a growth of $+35$, $+126$ and
$+278$~dB per $10^3$ steps, and the $a_4$ term is stable only when the
band top is near $3\,\ppw$, which is the operating point used here. As
$y\to2$ the exact-edge $\{1,\Lambda\}$ fit gives
$\tilde{\mathcal{A}}>1$ just above $y=1.70$
(Fig.~\ref{fig:splat-stab}b). The value is $0.99999902$ at $y{=}1.70$ and
$1.00021848$ at $y{=}1.80$, which is a gain above one at zero frequency.

\begin{table}[htbp]
\centering

\small
\begin{tabular}{@{}lll@{}}
\toprule
configuration & per step & method \\
\midrule
2D $\{1,\Lambda\}$ & $+0.93\%$ & event timer \\
2D $\{1,\Lambda,\Lambda_d\}$ & $+1.85\%$ & event timer \\
3D unfused & $+5.15\%$ & event timer \\
3D fused (default) & $+3.4\%$ & event timer \\
2D $\{1,\Lambda,\Lambda^2,\Lambda_d\}$ & $+6.56\%$ & event timer \\
3D $\{1,\Lambda,\Lambda^2,\Lambda_d\}$ & $+7.2\%$ & slope \\
\bottomrule
\end{tabular}
\caption{Measured cost of the SPLAT operator per step, relative to the solver
without the attenuation operator, on one GPU (RTX A6000). Event-timer rows are
hardware-timer measurements. The slope row is the
difference between runs of two lengths.}
\label{tab:splat-cost}
\end{table}

Table~\ref{tab:splat-cost} gives the measured cost of the operator. In
2D the term adds little cost, because
the pressure update already reads the centre pressure for its nonlinear
factor and the four neighbours of the Laplacian are in cache. In 3D the
six neighbour reads are not in cache, and evaluating the Laplacian in the
velocity update, where its reads coincide with those of the gradient,
recovers the time. This fused variant is algebraically identical to the
unfused one, with slab decays that agree to $4.0\times10^{-7}$.

\begin{table}[htbp]
\centering

\small
\begin{tabular}{@{}lp{0.42\textwidth}p{0.34\textwidth}@{}}
\toprule
& Fullwave~2.5, $N{=}2$ relaxation~\cite{fullwave25}
& SPLAT, $N{=}0$ \\
\midrule
band & \SIrange{1}{20}{MHz} ($4.3$ octaves)
     & one octave, top at $3\,\ppw$ \\
exponent & $y\in[0.4,2.0]$, per voxel
     & per material, each stable to $y\approx1.7$ \\
heterogeneity & $\alpha_0(\bm{x})$ and $y(\bm{x})$ per voxel
     & $\alpha_0(\bm{x})$ and $y(\bm{x})$, quantized to $0.1\%$ and $0.001$, at most $65535$ materials \\
dispersion & causal, $1.14\pm\SI{0.76}{m/s}$ ($\pm0.07\%$)
     & none \\
accuracy & mean NRMSE $2.61\pm1.83\%$ over $1328$ cases,
           $<2\%$ for $y\in[0.7,1.4]$
     & worst in-band $1.72\%$ (2D), $2.22\%$ (3D) \\
auxiliary state & $2N$ memory fields per axis
     & zero \\
calibration & Nelder--Mead, ${\sim}10$~h for $1328$ tables
     & \SI{7.6}{ms} per material, \SI{201}{ms} with $L_d$ \\
boundary & same formulation into the C-PML, reflections
           $<\SI{-50}{dB}$ for $y\le1.5$
     & \S\ref{sec:boundaries} \\
\bottomrule
\end{tabular}
\caption{Comparison of the relaxation formulation of Fullwave~2.5 and SPLAT. The
two columns are evaluated over different bands and with different error
measures, so their entries cannot be compared directly.}
\label{tab:splat-relax}
\end{table}

Table~\ref{tab:splat-relax} compares SPLAT with the relaxation
formulation. The accuracy row compares a mean error over a sweep of
materials and $4.3$ octaves with a worst in-band error for one material
over one octave, and the
calibration row compares a nonlinear fit of $2{+}4N$ parameters with a
$2\times2$ linear solve.

\subsection{Alternative calibrations for large exponents}
\label{sec:splat-alt}

The main text uses the four-coefficient option for $y = 2$ and for
exponents above the limit of the $\{1,\Lambda\}$ fit
(\S\ref{sec:splat-cost}). Two simpler alternatives exist. The first sets
$\tilde{\mathcal{A}} = 1$, so that the $a_2\Lambda$ term defines the
attenuation law. Its small-$k$ limit recovers $\alpha \propto f^2$
exactly and one match point determines $a_2$.
Matched at the geometric mid-band, it has a worst in-band error of
$13.1\%$ at the operating point. Across the octave the ratio
$|\Lambda|/(k\dx)^2$ decreases by $18.9\%$, so the operator alone has an
effective exponent of $y \simeq 1.70$, which is where
$\tilde{\mathcal{A}}$ crosses unity. The stability limit and this
residual therefore have the same cause. The second alternative adds the
biharmonic $\Lambda^2$, whose effective
exponent over this band is above three, so that $\tilde{\mathcal{A}}$
does not have to exceed unity. Matched at both band edges and at the
geometric mid-band, the three-coefficient fit has an error of $0.55$,
$0.59$ and $0.61\%$ at $y = 1.7$, $1.9$ and $2$ in 2D, and $0.46$,
$0.45$ and $0.46\%$ in 3D (Fig.~\ref{fig:splat}e). Evaluated over angle
as well as band, its error is $13.1\%$ in 2D and $16.6\%$ in 3D at
$y = 2$, because the compact Laplacian is anisotropic. The diagonal term
of the four-coefficient option corrects this.

\FloatBarrier
\section{Absorbing-layer profiles and measured performance}
\setcounter{figure}{0}\setcounter{table}{0}

Table~\ref{tab:bd-kappa} gives the truncation loss of a C-PML with
constant and graded $\kappa$ as a function of sampling, and
Table~\ref{tab:bd-ladder} gives the measured performance of each layer
in two dimensions. The cost of the textbook grading is small
when the layer is resolved and $40$~dB at $6\,\ppw$. The optimized layer
improves on the $16$-cell sponge by $7.1$~dB in three fewer cells without
adding a field. It is $36.5$~dB behind a C-PML with constant $\kappa$,
which adds six fields.

\begin{table}[h]
\centering
\small
\begin{tabular}{@{}lrrrr@{}}
\toprule
 & \multicolumn{3}{c}{truncation loss (dB)} & \\
\cmidrule(lr){2-4}
$\ppw$ & $\kappa$ constant & $\kappa_{\max}{=}2$ & $\kappa_{\max}{=}4$ & cost of grading \\
\midrule
$6$  & $-95.93$  & $-89.23$  & $-55.89$ & $40.0$~dB \\
$12$ & $-101.90$ & $-98.72$  & $-91.01$ & $10.9$~dB \\
$24$ & $-104.47$ & $-103.15$ & $-98.60$ & $5.9$~dB \\
\bottomrule
\end{tabular}
\caption{Truncation loss of a C-PML with constant and graded $\kappa$ as a
function of sampling, at $n_{\mathrm{pml}}{=}12$ ($21$ layer cells). The
last column is the difference between constant $\kappa$ and
$\kappa_{\max}{=}4$.}
\label{tab:bd-kappa}
\end{table}

\begin{table}[h]
\centering
\small
\begin{tabular}{@{}lrrl@{}}
\toprule
Family & layer cells & truncation (dB) & added state \\
\midrule
sponge, $n_{\mathrm{bdy}}{=}12$        & $20$ & $-22.5$  & none \\
sponge, $n_{\mathrm{bdy}}{=}16$        & $24$ & $-52.3$  & none \\
sponge, $n_{\mathrm{bdy}}{=}20$        & $28$ & $-58.2$  & none \\
sponge, $n_{\mathrm{bdy}}{=}40$        & $48$ & $-67.1$  & none \\
\addlinespace
optimized stretch $+$ taper, $n_{\mathrm{pml}}{=}12$ & $21$ & $-59.4$ & \textbf{none} \\
\addlinespace
C-PML, graded $\kappa$, $n_{\mathrm{pml}}{=}12$    & $21$ & $-55.9$  & $2N$ fields/axis \\
C-PML, constant $\kappa$, $n_{\mathrm{pml}}{=}12$  & $21$ & $-95.9$  & $2N$ fields/axis \\
\bottomrule
\end{tabular}
\caption{Truncation loss at $6\,\ppw$ for the validation source in two
dimensions.}
\label{tab:bd-ladder}
\end{table}

\FloatBarrier
\section{Verification of the differentiable twin}
\setcounter{figure}{0}\setcounter{table}{0}

This appendix reports the forward agreement for each physical term
(Table~\ref{tab:tw-parity}) and the verification steps for the gradients
(Table~\ref{tab:tw-ladder}) of \S\ref{sec:twin}.

\begin{table}[htbp]
\centering
\small
\begin{tabular}{@{}lr@{}}
\toprule
Term tested & $\varepsilon$ \\
\midrule
2D single transmit, frequency-flat $\mathcal{A}$ & $3.85\times10^{-7}$ \\
\quad the same, twin in double precision & $4.24\times10^{-7}$ \\
\quad $+$ nonlinear term active, $\beta{=}3.5$ & $4.06\times10^{-7}$ \\
\quad $+$ heterogeneous $\rho$, output every third step, zero-pressure cells & $4.14\times10^{-7}$ \\
2D single transmit, $M=6$ & $4.55\times10^{-7}$ \\
\addlinespace
2D, $4$ simultaneous transmits & $4.13\times10^{-7}$ \\
\addlinespace
Additive source, single transmit & $4.90\times10^{-7}$ \\
\addlinespace
2D SPLAT operator, Eq.~(\ref{eq:splat}) & $4.23\times10^{-7}$ \\
2D SPLAT, diagonal variant, simultaneous transmits & $5.46\times10^{-7}$ \\
\addlinespace
Stretched layer, Eq.~(\ref{eq:stretch}), single transmit & $3.37\times10^{-7}$ \\
Stretched layer $+$ SPLAT, simultaneous transmits & $4.78\times10^{-7}$ \\
\addlinespace
3D, frequency-flat $\mathcal{A}$ & $6.80\times10^{-7}$ \\
3D SPLAT operator & $5.51\times10^{-7}$ \\
3D SPLAT, diagonal variant & $8.86\times10^{-7}$ \\
3D stretched layer & $5.49\times10^{-7}$ \\
3D stretched layer $+$ SPLAT & $6.48\times10^{-7}$ \\
\bottomrule
\end{tabular}
\caption{Forward agreement $\varepsilon$ of Eq.~(\ref{eq:tw-parity}) between the
differentiable twin and the solver for the same input files. The
tolerance is $\varepsilon\le5\times10^{-6}$. The three-dimensional rows
also use $\beta{=}3.5$.}
\label{tab:tw-parity}
\end{table}

In Table~\ref{tab:tw-parity} the twin runs in single precision on the
GPU except where stated. The sound speed of the 2D test case is
heterogeneous, so the per-zone assignment of the stencil coefficients is
tested in its general form. The 2D test case is
strongly nonlinear, with $(1{+}2\beta)p/K\approx7\times10^{-2}$, while
the 3D test case reaches only $3.6\times10^{-5}$. Several terms are not
modelled by the twin and are therefore not
verified by Table~\ref{tab:tw-parity}. They are the optional biharmonic
term of the SPLAT operator, the 3D additive source, two source types that
exist only in 2D, and the second rhombus class of the 3D configuration
(\S\ref{sec:st-rhombus}). The
3D SPLAT rows are compared with the unfused form of the operator, and the
fused form is tested separately on a slab to $10^{-5}$. The value of
$\varepsilon$ is a maximum of single-precision differences, so its third
digit is not significant.

\subsection{Verification steps}
\label{sec:tw-certladder}

Table~\ref{tab:tw-ladder} lists which implementation was verified
against which reference and with what tolerance. Step $0$ compares the automatic
differentiation of the twin with central differences at an amplitude at
which the nonlinear term is active. Step $1$ is a
randomized dot-product test,
$\langle J\delta\bm{\theta},\bm{q}\rangle=\langle\delta\bm{\theta},J^{\mathsf{T}}\bm{q}\rangle$,
on a medium that is heterogeneous in $c$ and $\rho$. Steps $2$--$4$ use
the 3D test case of Table~\ref{tab:tw-parity}. The GPU adjoint of steps
$3$--$4$ implements a reduced scheme. It
covers $M=8$, one rhombus class, the frequency-flat $\mathcal{A}$ and the
unfused SPLAT operator with its isotropy term, without the biharmonic
term of the SPLAT operator, the stretched
layer, or the two-class rhombus configuration. It computes the partial
derivatives with respect to $K$, $\rho$, $\beta$, $\mathcal{A}$ and the
source traces, which are combined through $K=\rho c^{2}$, so step $3$
compares five gradient fields. Step $3'$ repeats step $3$ with the SPLAT
operator on a medium of three materials, with the sponge and with the
optimized layer. It adds the
gradients with respect to the attenuation coefficients, per cell and per
material. Step $3''$ repeats step $3$ with the optimized layer, which in
3D is an amplitude taper and enters through $\mathcal{A}$. Steps $3$,
$3'$ and $3''$ are the only steps that connect
the GPU adjoint to an implementation that has been compared with the
solver.

\begin{table}[htbp]
\centering
\small
\footnotesize
\setlength{\tabcolsep}{4pt}
\begin{tabular}{@{}lllll@{}}
\toprule
Step & Implementation & Reference & Compared quantity & Measured / tolerance \\
\midrule
$0$  & twin AD              & central differences       & $5$ parameter fields, double  & within / $10^{-7}$ abs. \\
$0'$ & twin, checkpointed   & twin, all states stored   & forward output, gradient      & identical / $10^{-12}$ rel. \\
$1$  & derived 2D adjoint   & twin AD                   & identity, each field, double  & $<10^{-12}$ / $10^{-12}$ \\
$2$  & 3D twin              & 3D Fullwave solver        & receiver recording, single    & $6.80\times10^{-7}$ / $5\times10^{-6}$ \\
$3$  & GPU 3D adjoint       & 3D twin AD                & largest of $5$ fields, single & $3.16\times10^{-5}$ / $2\times10^{-4}$ \\
$3'$ & \quad with SPLAT       & 3D twin AD                & all but $\beta$, single & $2\times10^{-6}$ / $2\times10^{-4}$ \\
     &                      &                           & $\beta$, sponge & $5.8\times10^{-5}$ / $2\times10^{-4}$ \\
     &                      & 3D twin AD, double        & $\beta$, optimized layer & $3.9\times10^{-4}$ / $4.6\times10^{-4}$ \\
$3''$ & \quad optimized layer & 3D twin AD          & largest of $5$ fields, single & $1.4\times10^{-4}$ / $2\times10^{-4}$ \\
$4$  & GPU adjoint, checkpointed & the same, all states stored & gradient output           & identical \\
\bottomrule
\end{tabular}
\caption{Verification steps for the gradients. AD denotes automatic
differentiation, single and double denote the floating-point precision,
and identical outputs agree in all bits.}
\label{tab:tw-ladder}
\end{table}

\end{document}